\documentclass{article}
\usepackage[letterpaper,top=2cm,bottom=2cm,left=3cm,right=3cm,marginparwidth=1.75cm]{geometry}
\usepackage{tfrupee}
\usepackage{eurosym}
\usepackage[utf8]{inputenc}
\usepackage{xcolor}
\usepackage{amsmath, amssymb, amsthm, hyperref}
\usepackage{amsthm}
\usepackage{cite}
\usepackage[normalem]{ulem}
\usepackage[most]{tcolorbox}
\usepackage{physics}
\usepackage{graphicx}
\usepackage{subcaption}
\usepackage[T1]{fontenc}

\newtheorem{theorem}{Theorem}[section]
\newtheorem{proposition}[theorem]{Proposition}
\newtheorem{lemma}[theorem]{Lemma}

\theoremstyle{definition}
\newtheorem{definition}[theorem]{Definition}

\newtheorem{corollary}[theorem]{Corollary}

\theoremstyle{remark}

\newtcolorbox{fiscalbox}{
  colback=blue!5!white,
  colframe=blue!75!black,
  title=Fiscal Interpretation,
  coltitle=black,
  fonttitle=\bfseries,
  enhanced,
  attach title to upper,
  after title={\medskip\\}
}

\title{Can Both Parties Get Richer? \\ A Theory for the Trade of Quantum Resources}
\author{
    Dhruv Baheti\thanks{\href{mailto:dhruv.baheti@phdstud.ug.edu.pl}
    {dhruv.baheti@phdstud.ug.edu.pl}},
    Chirag Srivastava,
    Karol Horodecki
    \\[0.6em]
    \small Institute of Informatics, National Quantum Information Centre,\\
    \small Faculty of Mathematics, Physics and Informatics, University of Gda\'nsk,\\
    \small Wita Stwosza 57, 80-308 Gda\'nsk, Poland
}

\date{\small\today}

\begin{document}

\maketitle

\begin{abstract}

We introduce a resource-theoretic framework for the trade of quantum resources between spatially separated agents subject to distinct local operational constraints and a shared global constraint imposed by the infrastructure mediating the transfer. The simultaneous imposition of local and global operational constraints gives rise to a multi-resource theory for each agent. Whenever these theories admit full asymptotic equivalence, quantum resource trade can be analyzed directly in terms of resource budgets specified by the corresponding resource monotones. We show that the multi-resource theory of coherence and purity satisfies this condition. The framework explicitly accounts for the resource cost of establishing a quantum channel. For a prescribed transfer channel and fixed resource preferences, we characterize the optimal IID resource yield attainable for a given source allocation and the minimum source expenditure
required to meet a prescribed destination requirement. As an application, we study coherence trade between agents whose free states and operations are defined with respect to different bases, while the global infrastructure is constrained by a resource theory of purity. We show that while both agents can increase their local coherence holdings, the purity expenditure associated with communication imposes a finite upper bound on the number of exchanges sustainable from finite initial resource holdings. 
\end{abstract}

\section{Introduction}
\label{sec:introduction}


The constraints on an agent's capabilities are determined by the operational context. For example, reading is impossible in a completely dark room, but becomes possible when sufficient light is available. 
Quantum resource theories (QRTs) provide a systematic framework for characterizing the capabilities and limitations of quantum systems under operational constraints~\cite{Chitambar19}. Quantum states and operations that are freely available within the specified operational constraints are termed \emph{free}, while those that are not freely available are regarded as \emph{resources}. Resources can provide operational advantages, enabling tasks or performance unattainable using only free states and free operations. Depending on the choice of operational constraints and the associated free sets, different QRTs emerge, each capturing a distinct form of quantum resource. Prominent examples include the resource theories of entanglement~\cite{HHHH09}, steering~\cite{Gallego15,Uola20}, nonlocality~\cite{Brunner05,Karvonen21}, coherence~\cite{Plenio14,Winter16,Srivastava21}, magic~\cite{Veitch14,Howard17}, athermality~\cite{Brandao13}, purity~\cite{Horodecki13}, and non-Markovianity~\cite{Gangwar25}, each offering distinct operational advantages, such as quantum communication through entanglement~\cite{Ekert91,Ben92,Ben93}, universal quantum computation through magic~\cite{Bravyi05}, and work extraction from non-equilibrium states through athermality~\cite{Horodecki2013,Brandao13}.

QRTs induce resource measures or monotones to quantum states, quantifying their usefulness relative to a specified set of operational constraints~\cite{Chitambar19}. Consequently, a given quantum state may possess different degrees of resourcefulness depending on the operational framework under consideration. In particular, a state that is resource-free, or has negligible resource content, for one agent may serve as a valuable resource for another agent governed by a different set of operational constraints. Motivated by this, we introduce a general framework for trading quantum resources among agents subject to different operational constraints. A central thesis of this work is that resource transfer among spatially separated agents requires accounting for the role of a transfer channel, established by a global agent subject to resource-theoretic constraints that may differ from those governing the sender and receiver.

To account for the resources required to mediate such transactions, we impose a common operational constraint on the participating agents and the global infrastructure. This prevents the agents from freely generating the resources required to establish their communication channels. Otherwise, an agent could freely generate resources for another agent, making the notion of resource trade operationally trivial. Thus quantum resource trade  naturally leads to a setting in which agents are subjected to multiple quantum resource theories, rather than a single theory. Several approaches to multi-resource theories have been developed. One line of work studies the resource-theoretic structure of quantum resources in distributed settings, including constraints associated with entanglement~\cite{HHHHOSS03,SVW05,Lew16,Lew17,Adesso19,Dutil2011,Lami20,Jar02,Eisert02,Giedke02,Chitambar16,OHHH02,Bistro26,Ganardi25,Gu25}, while another adopts an axiomatic approach to characterizing composite QRTs from general operational principles~\cite{Sparaciari17,Sparaciari2020firstlawofgeneral,WojewodkaSciazko2024resourceengines, ganardi2026}. Here, we adopt the framework of~\cite{Sparaciari2020firstlawofgeneral} with suitable relaxations to characterize resource trade between local agents through a shared communication infrastructure.

Quantum resource trade shares with the composite QRT framework of \cite{ganardi2026} the premise that agents operate under different local constraints. While \cite{ganardi2026} derives abstract conversion bounds across compatible networks, we specify the nature of the transfer infrastructure and quantify the resource a receiver can gain for a given expenditure by the sender. Multiple resources also arise in quantum waste-management tasks~\cite{HSSD25}, where operational constraints are progressively increased to distill subsequent resources. Such a setting is naturally motivated to extract a different resource from the discarded quantum systems of another resource distillation process. In contrast, the resource trade scenario involves multiple spatially separated agents operating under potentially different constraints and provides an open-market setting for the exchange of quantum resources.

Within this setting, we address two complementary questions. Given a resource allocation at the sender's laboratory, what is
the optimal resource yield attainable at the receiver? Conversely, what is the minimum allocation required to deliver
a prescribed resource yield? We formulate these problems through multi-objective conversion interfaces and incorporate the
resource expenditure associated with communication through two corresponding asset contracts. Under full asymptotic equivalence, these transactions admit a description entirely in terms of resource budgets.

As an application, we investigate coherence trade between agents with different reference bases, subject to a common purity constraint. We establish full asymptotic equivalence for the coherence--purity multi-theory and demonstrate that, for mutually unbiased reference bases, both agents can simultaneously gain local coherence through resource exchange. The purity required to implement communication nevertheless limits the number of exchanges sustainable from finite initial holdings.

\section{Scenario and Formalism}
\label{sec:scenario_formalism}

We consider two spatially separated agents, Alice and Bob, each  governed by a local resource theory $\mathcal{R}_A := (\mathcal{F}_A, \mathcal{O}_A)$ and $\mathcal{R}_B := (\mathcal{F}_B, \mathcal{O}_B)$ respectively, defined on isomorphic finite-dimensional Hilbert spaces, $\mathcal{H}_A \simeq \mathcal{H}_B \simeq \mathcal{H}_d$, who wish to trade quantum resources. At the simplest level, one might imagine this reduces to a problem entirely internal to the two participants: Alice holds a state, and Bob seeks to extract resource from it under his own local resource theory. Importantly, the state need not itself be resourceful according to Alice's theory: a state that is free for Alice may nevertheless be resourceful for Bob. This picture quietly assumes, however, that whatever mediates the physical delivery of that state from Alice's laboratory to Bob's imposes no constraint of its own and carries no cost. This assumption cannot be maintained: it would mean the constraints of $\mathcal{R}_A$ and $\mathcal{R}_B$ were never actually binding, since either agent could always route around them by appeal to the other's reference frame.

\medskip

The resolution is to recognize that physically transporting a quantum system between spatially separated laboratories is itself a nontrivial physical process, realized concretely by, e.g., optical fibres~\cite{Valivarthi2016Teleportation}, satellite downlinks~\cite{Yin2017Satellite}, or chains of quantum repeaters~\cite{Briegel1998Repeaters}, and must therefore be given resource-theoretic standing of its own.

\begin{definition}[Transfer Channel]\label{def:transfer-channel}
The bridge between laboratories is physically mediated by the \emph{Transfer Channel} $\Lambda : S(\mathcal{H}_A) \to S(\mathcal{H}_B)$, a completely positive trace-preserving (CPTP) map taking states from the source Hilbert space to the target. $\Lambda$ represents the physical infrastructure required to move the quantum carrier across the labs.
\end{definition}

The implementation of the transfer channel is governed by operational constraints that need not coincide with those of either laboratory. We associate the infrastructure with a global resource theory $\mathcal R_G := (\mathcal F_G,\mathcal O_G)$, whose resource constraints apply throughout the network. The operations available to the infrastructure provider are additionally subject to the spatial and technological restrictions of the communication architecture. Accordingly, we distinguish between the maximal set of local free operations $\mathcal O_G^{\mathrm{loc}}$ and the set of  channel-implementation operations $\mathcal O_G^{\mathrm{ch}}$, which may include non-local operations. Both are contained in the globally free operations,
\begin{equation}
    \mathcal O_G^{\mathrm{loc}},
    \mathcal O_G^{\mathrm{ch}}
    \subseteq \mathcal O_G.
\end{equation}

Let $\mathcal H_G$ denote the Hilbert space of the implementation resource. The family of transfer channels realizable by the infrastructure is
\begin{equation}
    \mathfrak C_{G,A\to B}
    :=
    \left\{
    \Lambda:
    \Lambda(\gamma)
    =
    \mathcal E(\gamma\otimes\mathcal K(\omega)),
    \quad
    \mathcal E\in\mathcal O_{G}^{\mathrm{ch}},
    \quad
    \mathcal K\in\mathcal O_{G}^{\mathrm{loc}},
    \quad
    \omega\in\mathcal S(\mathcal H_G)
    \right\},
\end{equation}
where the operations $\mathcal E$ and $\mathcal K$ act as
\begin{equation}
    \mathcal E : \mathcal S(\mathcal H_A\otimes\mathcal H_G)
    \longrightarrow \mathcal S(\mathcal H_B), \qquad \mathcal K : \mathcal S(\mathcal H_G)
    \longrightarrow \mathcal S(\mathcal H_G).
\end{equation} 
Among these realizable channels, we restrict attention to those compatible with the operational constraints of both local resource theories. Letting $\mathbb I_{A\to B}$ denote the identity channel under a fixed identification of $\mathcal H_A\simeq\mathcal H_B$, we define the admissible transfer channels as
\begin{equation}
    \label{eq:transfer_compatibility}
    \Lambda\in\mathfrak C_{G,A\to B}^{\mathrm{adm}}
    :=
    \mathfrak C_{G,A\to B}
    \cap
    (\mathbb I_{A\to B}\circ\mathcal O_A)
    \cap
    (\mathcal O_B\circ\mathbb I_{A\to B}).
\end{equation}
This restriction ensures that the transfer channel itself cannot increase either agent's local resource valuation, while permitting the same transmitted state to possess different resource values under the two local theories. We consider a high-volume provider of generic communication services, whose channel-implementation operations $\mathcal O_G^{\mathrm{ch}}$ are confined to a limited family of communication primitives compatible with Eq.~\eqref{eq:transfer_compatibility}.

\begin{figure}[htbp]
  \centering
  \includegraphics[width=0.85\linewidth]{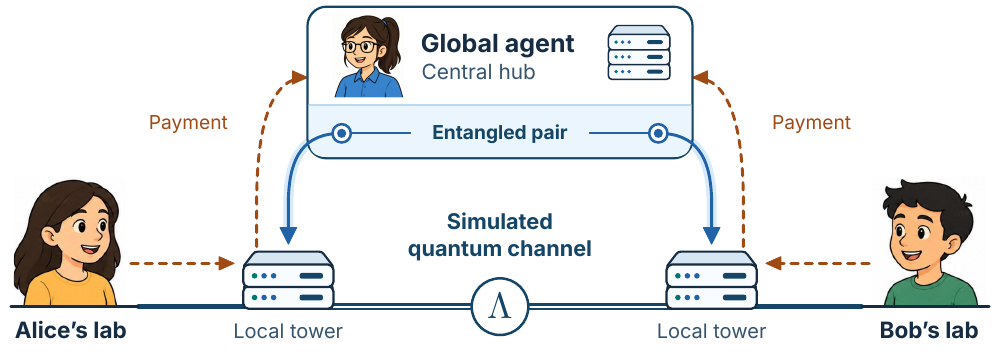}
  \caption{An illustrative entanglement-based realization of the communication infrastructure. The global agent distributes entangled pairs between local service facilities to implement the effective transfer channel $\Lambda$. Dashed arrows indicate the alternative payment collection routes, depending on which agent bears the channel implementation cost.}
  \label{fig:network}
\end{figure}

We further idealize the provider's dedicated links for payment collection and distribution of implementation resources,
illustrated in Fig.~\ref{fig:network}, as lossless and assign no additional resource expenditure to their use. These links remain under the exclusive control of the infrastructure provider. The operational motivation for this architecture and its relation to existing frameworks for distributed resource manipulation~\cite{ganardi2026} are discussed in Appendix~\ref{app:network_structure}.

Symmetrically, the global constraint must also be respected within the laboratories. Otherwise, the local agents could freely
generate resources required by the infrastructure, rendering its resource restrictions ineffective. Accordingly, each laboratory is governed by the induced multi-resource theory
\begin{equation}
    \vec{\mathcal R}_X
    :=
    (\vec{\mathcal F}_X,\vec{\mathcal O}_X),
    \qquad
    \vec{\mathcal F}_X
    :=
    \mathcal F_X\cap\mathcal F_G,
    \qquad
    \vec{\mathcal O}_X
    :=
    \mathcal O_X\cap\mathcal O_G = \mathcal O_X\cap\mathcal O_G^{\mathrm{loc}},
    \label{eq:induced_multitheory}
\end{equation}
where $X\in\{A,B\}$ and the last equality is obtained as a consequence of the fact the operations $\mathcal{O}_X$ are assumed a priori to be local in the laboratory of agent $X$. This construction follows the intersection-based formulation of multi-resource theories~\cite{Sparaciari2020firstlawofgeneral}. Each agent's admissible operations consequently preserve both the local and global resource constraints. The structure of such multi-resource theories is discussed further in Appendix~\ref{app:single_and_multi_resource}. For notational convenience, we also represent the global theory as an induced multi-resource theory by adjoining a trivial resource theory \(\mathcal R_{\mathrm{triv}}:=(\mathcal S(\mathcal H),\mathrm{CPTP})\), under which all quantum states and operations are free. The resulting multi-theory, denoted by \(\vec{\mathcal R}_G := (\mathcal R_{\mathrm{triv}},\mathcal R_G)\), is operationally equivalent to \(\mathcal R_G\).

\subsection{Single-Shot Resource Transfers}
\label{subsec:general_transfer}

We consider Alice and Bob initially holding states $\rho_A$ and $\rho_B$, respectively. Each agent's initial holdings are assumed to have the product form
\begin{equation}
    \rho_X=\eta_X\otimes\sigma_X,
    \qquad X\in\{A,B\},
    \label{eq:initial_holdings}
\end{equation}
where $\eta_X$ denotes the passive holdings of agent $X$, while $\sigma_X$ contains the systems allocated to the transaction. Throughout the main text, the passive holdings are assumed to remain untouched during the transaction. More general constructions in which the passive holdings may participate in local processing, including catalytic transformations, are discussed in Appendix~\ref{app:relaxing_fae}.

\begin{definition}[Resource Transfer Protocol]
\label{def:resource_transfer_protocol}
Consider a prescribed transfer channel $\Lambda:\mathcal S(\mathcal H_A)\to \mathcal S(\mathcal H_B)$. An admissible resource transfer protocol $\mathsf P^{A\to B}$ consists of the following:

\begin{enumerate}
    \item Alice and Bob may perform local operations $\mathcal E_X\in\vec{\mathcal O}_X$ on their respective active holdings.

    \item The agent $X\in\{A,B\}$ responsible for the channel payment supplies a state $\omega_X$ to the global provider. The payment is admissible if there exist operations $\mathcal K\in\mathcal O_G^{\mathrm{loc}}$ and $\mathcal E\in\mathcal O_G^{\mathrm{ch}}$ such that
    \begin{equation}
    \begin{aligned}
        \Lambda(\gamma)
        =
        \mathcal E(\gamma\otimes\mathcal K(\omega_X))
        \qquad
        \forall\gamma\in\mathcal S(\mathcal H_A).
    \end{aligned}
    \label{eq:payment_implementability}
    \end{equation}

    \item Alice prepares an input state $\gamma_A$ using her admissible local operations and transmits it through the prescribed channel, delivering $\Lambda(\gamma_A)$ to Bob. Bob may subsequently perform admissible local processing on the received state and his remaining active holdings.
\end{enumerate}

The transfer and channel payment assets are assumed to be prepared independently. Accordingly, the active holdings take the form
\begin{equation}
\begin{aligned}
    \text{Alice pays:}\qquad
    &\sigma_A=\gamma_A\otimes\omega_A,\\
    \text{Bob pays:}\qquad
    &\sigma_A=\gamma_A,
    \qquad \sigma_B=\omega_B,
\end{aligned}
\end{equation}
where Bob has no initial active holdings in the first case. The protocol produces final local holdings
\begin{equation}
    \rho_X'
    =
    \eta_X\otimes\sigma_X',
    \qquad X\in\{A,B\},
    \label{eq:final_holdings}
\end{equation}
where $\sigma_X'$ contains any active systems retained or received by agent $X$ after the transaction.
\end{definition}

The preceding protocol specifies resource transfers through the initial quantum states and admissible operations of the participating agents. We next consider the asymptotic regime, in which, under the appropriate assumptions, the resource requirements of such transactions can be characterized solely through regularized resource monotones.

\subsection{Asymptotic Resource Transfers}
\label{subsec:budget_transfer}

In asymptotically reversible single-resource theories, state interconversion can be characterized through a single regularized resource monotone. For multi-resource theories, a more natural starting point is the \emph{asymptotic equivalence property}, which guarantees asymptotic interconversion at unit rate between states with identical resource vectors \cite{Sparaciari2020firstlawofgeneral}. For the budget-level description of resource trade, it is convenient to extend this accessibility to states whose resource vectors are componentwise bounded by that of the initial state. We therefore introduce a stronger property, termed \emph{full asymptotic equivalence}. The relationship between these notions is discussed in Appendix~\ref{app:reversibility}.

For each resource theory $\mathcal R_X$, with $X\in\{A,B,G\}$, we consider a resource monotone $M_X$ admitting the regularization
\begin{equation}
    M_X^\infty(\rho)
    :=
    \lim_{n\to\infty}
    \frac{1}{n}M_X(\rho^{\otimes n}).
    \label{eq:regularized_resource}
\end{equation}
The regularized monotones are extensive on IID product states, satisfying $M_X^\infty(\rho^{\otimes k}) =kM_X^\infty(\rho)$ for every positive integer $k$. The corresponding resource valuation of a state under the induced multi-theory of local agent $X$ is
\begin{equation}
    \vec M_X^\infty(\rho)
    :=
    \bigl(
        M_X^\infty(\rho),
        M_G^\infty(\rho)
    \bigr)^T,
    \qquad X\in\{A,B\}.
    \label{eq:regularized_resource_vector}
\end{equation}
For the trivial extension of the global theory introduced above, the corresponding vector is $\vec M_G^\infty(\rho) := (0,M_G^\infty(\rho))^T$. Throughout, we consider resource monotones satisfying the regularity conditions M3--M7 of Ref.~\cite{Sparaciari2020firstlawofgeneral}. We also assume Alice and Bob exchange elementary quantum systems of dimension $d$, so that $\mathcal H_A\simeq\mathcal H_B\simeq\mathcal H_d$. Composite assets and auxiliary resources may occupy tensor powers $\mathcal H_d^{\otimes k}$, where $k$ is a fixed positive integer. We consider the corresponding extensions of the local and global resource theories to these composite systems.

\begin{definition}[Full Asymptotic Equivalence]
\label{def:asym-rev}
A multi-resource theory $\vec{\mathcal R}_X$ satisfies \emph{full asymptotic equivalence} with respect to $\vec M_X^\infty$ if, for every pair of states $\rho,\sigma\in\mathcal S(\mathcal H)$ satisfying
\begin{equation}
    \vec M_X^\infty(\rho)
    \succeq
    \vec M_X^\infty(\sigma),
\end{equation}
there exists a sequence of free operations $\{\mathcal E_{X,n}\}_{n\in\mathbb N}$, with $\mathcal E_{X,n}\in\vec{\mathcal O}_X^{(n + o(n))}$, and ancillary states $\alpha_{X,n} \in \mathcal{S}(\mathcal{H}^{\otimes o(n)})$, such that
\begin{equation}
    \lim_{n\to\infty}
    \left\|
        \widetilde{\mathcal E}_{X,n}
        (\rho^{\otimes n})
        -
        \sigma^{\otimes n}
    \right\|_1
    =0,
    \label{eq:full_asymptotic_equivalence}
\end{equation}
where
$\widetilde{\mathcal E}_{X,n}(\cdot)
:= \Tr_{A_n}{[\mathcal E_{X,n}(\cdot\otimes\alpha_{X,n})]}$.
\end{definition}

Full asymptotic equivalence thus characterizes the set of asymptotically attainable IID assets at unit rate entirely through the resource vector of the initial state. For the budget-level formulation developed below, we assume that the induced multi-theories $\vec{\mathcal R}_A$ and $\vec{\mathcal R}_B$ satisfy full asymptotic equivalence on $\mathcal H_d^{\otimes k}$ for every fixed positive integer $k$. Independently, we assume that the global single-resource theory $\mathcal R_G$ is \textit{locally} asymptotically reversible on $\mathcal H_d^{\otimes k}$ under the set of operations $\mathcal{O}_G^{\mathrm{loc}}$, allowing the infrastructure provider to perform asymptotic resource conversions within its laboratory. Full asymptotic equivalence provides a sufficient operational foundation for the budget-level formulation. Alternative constructions based on catalytic transformations and resource batteries are discussed in Appendix~\ref{app:relaxing_fae}.

\medskip

We consider asymptotic transactions involving $n$ independent uses of a prescribed transfer channel $\Lambda$, with transmitted assets of the form $\gamma_A^{\otimes n}$, where $\gamma_A\in\mathcal S(\mathcal H_A)$. For each channel, we fix an implementation-resource Hilbert space $\mathcal H_G=\mathcal H_d^{\otimes k}$, where $k$ is a positive integer independent of $n$. The paying agent $X\in\{A,B\}$ supplies an IID payment state $\omega_X^{\otimes n}$, with $\omega_X\in\mathcal S(\mathcal H_G)$, providing one payment system per channel use. Accordingly, the initial holdings take one of the following forms:
\begin{equation}
\begin{aligned}
    \text{Alice pays:}\qquad
    &\rho_A=\eta_A\otimes\gamma_A^{\otimes n}
    \otimes\omega_A^{\otimes n},
    &&\rho_B=\eta_B,\\
    \text{Bob pays:}\qquad
    &\rho_A=\eta_A\otimes\gamma_A^{\otimes n},
    &&\rho_B=\eta_B\otimes\omega_B^{\otimes n}.
\end{aligned}
\end{equation}
The infrastructure processes the supplied payment to obtain the implementation resources required for $\Lambda$. We quantify this requirement through the following definition.

\begin{definition}[Channel Simulation Cost]
\label{def:channel_simulation_cost}
Let $\mathfrak I(\Lambda)$ denote the set of implementation states $\omega\in\mathcal S(\mathcal H_G)$ for which there exists an operation $\mathcal E\in\mathcal O_G^{\mathrm{ch}}$ satisfying
\begin{equation}
    \Lambda(\gamma)
    =
    \mathcal E(\gamma\otimes\omega),
    \qquad
    \forall\gamma\in\mathcal S(\mathcal H_A).
\end{equation}
The regularized \emph{Simulation Fee} of the transfer channel
$\Lambda$ is defined as
\begin{equation}
    M_G^\infty(\Lambda)
    :=
    \inf_{\omega\in\mathfrak I(\Lambda)}
    M_G^\infty(\omega).
    \label{eq:simulation_cost}
\end{equation}
\end{definition}

We assume that $\mathfrak I(\Lambda)$ is nonempty and compact, so that continuity of $M_G^\infty$ ensures that the simulation
fee is attained by some implementation state $\omega^*\in\mathfrak I(\Lambda)$. By local asymptotic reversibility of the global theory, any payment state $\omega_X$ satisfying $M_G^\infty(\omega_X)\geq M_G^\infty(\Lambda)$ can be asymptotically converted into $\omega^*$ at unit rate. That is, there exists a sequence of collective local conversions $\widetilde{\mathcal K}_n$, assisted by sublinear ancillary resources, satisfying
\begin{equation}
    \left\|
        \widetilde{\mathcal K}_n(\omega_X^{\otimes n})
        -
        (\omega^*)^{\otimes n}
    \right\|_1
    \longrightarrow 0.
    \label{eq:asymptotic_payment_conversion}
\end{equation}

Let $\mathcal E^*$ be the implementation operation associated with $\omega^*$. Applying this operation independently to each transmitted system realizes the effective channel $\widetilde\Lambda_n(\cdot):= (\mathcal E^*)^{\otimes n} (\cdot\otimes\widetilde{\mathcal K}_n(\omega_X^{\otimes n}))$. Contractivity of the trace norm under CPTP maps and its multiplicativity under tensor products bound the output trace distance uniformly over all inputs.
\begin{equation}
\begin{aligned}
    \left\|
        \widetilde\Lambda_n-\Lambda^{\otimes n}
    \right\|_\diamond
    &=
    \sup_{\rho\in\mathcal S(\mathcal H_{RA^n})}
    \left\|
        (\mathcal E^*)^{\otimes n}
        \left(
            \rho\otimes
            \left[
                \widetilde{\mathcal K}_n(\omega_X^{\otimes n})
                -(\omega^*)^{\otimes n}
            \right]
        \right)
    \right\|_1\\
    &\leq
    \left\|
        \widetilde{\mathcal K}_n(\omega_X^{\otimes n})
        -(\omega^*)^{\otimes n}
    \right\|_1
    \longrightarrow 0.
\end{aligned}
\label{eq:asymptotic_channel_simulation}
\end{equation}
Thus, an IID payment satisfying the simulation fee enables asymptotically faithful implementation of the prescribed IID transfer channel. 

\subsection{Budget-Level Resource Accounting}

We now turn to the resource holdings of the local agents. For each agent $X$, the complete quantum state $\rho_X$ constitutes its portfolio of resources, whose valuation under the induced multi-theory defines its resource balance.

\begin{definition}[Portfolio Ledger]
\label{def:ledger}
The \emph{Portfolio Ledger} of agent $X\in\{A,B\}$ records the resource balance of its current holdings $\rho_X$,
\begin{equation}
    \vec L_X
    :=
    \vec M_X^\infty(\rho_X)
    =
    \begin{pmatrix}
        L_X^{(l)}\\
        L_X^{(g)}
    \end{pmatrix}
    \in\mathbb R_{\geq0}^2,
    \label{eq:portfolio_ledger}
\end{equation}
where $L_X^{(l)}$ and $L_X^{(g)}$ denote the local and global resource valuations, respectively.
\end{definition}

\smallskip

The two components of the ledger are not independent resource accounts, but simultaneous valuations of the same physical holdings. In a particular transaction, only a portion of these holdings is committed, as specified by the decomposition $\rho_X=\eta_X\otimes\sigma_X$ introduced in Eq.~\eqref{eq:initial_holdings}. We call the resource allocation committed to a transaction the agent's \emph{Budget}, denoted by $\vec{\mathcal B}_X\in\mathbb R_{\geq0}^2$.

\smallskip

For resource accounting, we assume that the regularized monotones are additive across the independently prepared subsystems involved
in a transaction, in accordance with property M2 of Ref.~\cite{Sparaciari2020firstlawofgeneral}. When the same agent is responsible for both the transfer and the channel payment, additivity is also assumed across the partition separating the transfer and payment assets. For all other product decompositions within the passive and active systems, only subadditivity is assumed. In particular, the agent's balance can be decomposed as
\begin{equation}
    \vec L_X
    =
    \vec M_X^\infty(\eta_X)
    +
    \vec M_X^\infty(\sigma_X).
    \label{eq:balance_decomposition}
\end{equation}
Since the passive holdings are unchanged, the corresponding ledger update satisfies
\begin{equation}
    \vec L_X'-\vec L_X
    =
    \vec M_X^\infty(\sigma_X')
    -
    \vec M_X^\infty(\sigma_X).
    \label{eq:ledger_update}
\end{equation}
Under our assumption of product IID preparation, we obtain the following ledger evolutions.
\begin{equation}
\begin{aligned}
    \textrm{Alice Pays:} \qquad &\vec L_A' = \vec L_A - n\vec M_A^\infty(\gamma_A) - n\vec M_A^\infty(\omega_A) + o(n), &&\vec L_B' = \vec L_B + n \vec M_B^\infty(\Lambda(\gamma_A)) + o(n). \\
    \textrm{Bob Pays:} \qquad &\vec L_B' = \vec L_B + n \vec M_B^\infty(\Lambda(\gamma_A)) - n\vec M_B^\infty(\omega_B) + o(n), &&\vec L_A' = \vec L_A - n\vec M_A^\infty(\gamma_A) + o(n).
\end{aligned}
\end{equation} 
Henceforth, we retain only the leading-order contributions to the ledger updates, neglecting sublinear corrections whose relative magnitude vanishes as $n\to\infty$.

\smallskip

The resource change associated with a transaction can be evaluated directly from the active holdings. A proposed budget must be
supported by the resources available to the agent. In particular, the componentwise condition
\begin{equation}
    \vec L_X\succeq\vec{\mathcal B}_X
    \label{eq:solvency}
\end{equation}
is a necessary \emph{solvency condition}. A sufficient condition for budget-level solvency is that the committed budget be covered
by the active holdings alone, namely $\vec M_X^\infty(\sigma_X)\succeq\vec{\mathcal B}_X$.

\smallskip

We can now formulate the two complementary resource-transfer problems illustrated in Fig.~\ref{fig:both} in terms of multi-resource budgets:

\begin{figure}[htbp]
  \centering
  \begin{subfigure}[b]{0.48\textwidth}
    \centering
    \includegraphics[width=\linewidth]{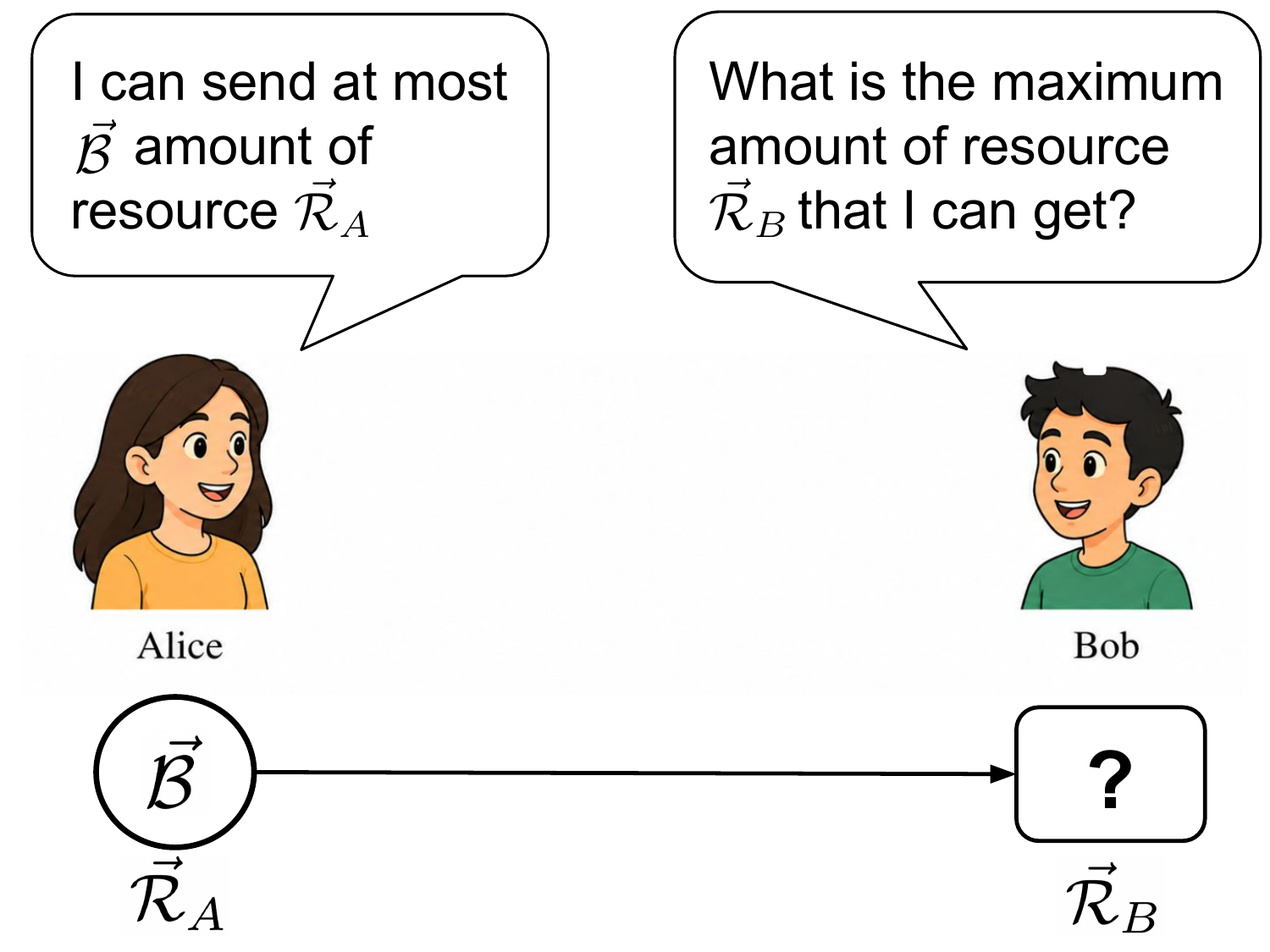}
    \caption{}
    \label{fig:first}
  \end{subfigure}
  \hfill
  \begin{subfigure}[b]{0.48\textwidth}
    \centering
    \includegraphics[width=\linewidth]{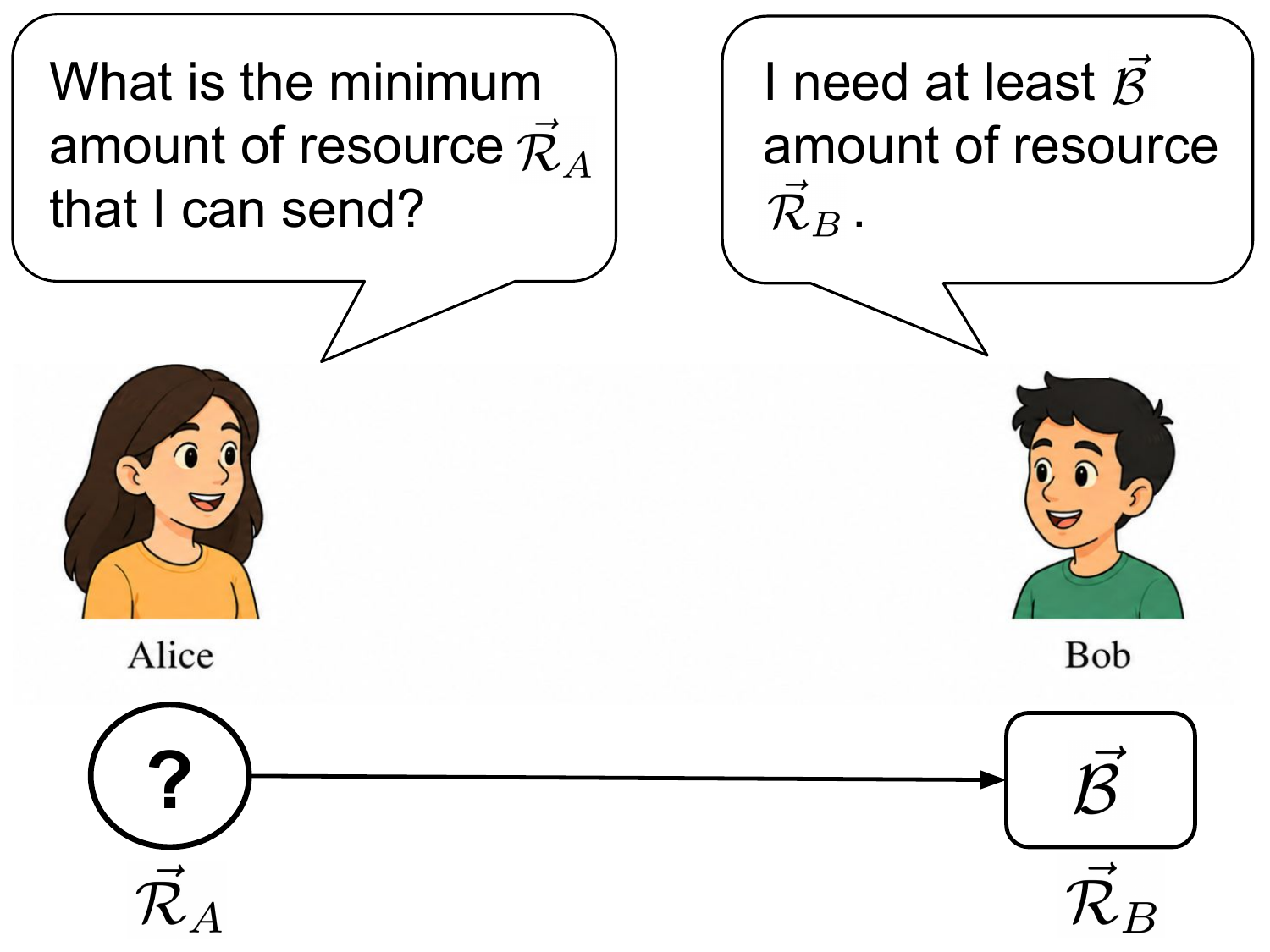}
    \caption{}
    \label{fig:second}
  \end{subfigure}
  \caption{Schematics for (a) the fixed-budget transfer problem and (b) the fixed-yield transfer problem.}
  \label{fig:both}
\end{figure}

\begin{centering}
\paragraph{The Fixed-Budget Transfer}
\begin{quote}
\itshape
\centering
``Given a fixed multi-resource budget allocated by Alice, what is the maximal resource yield attainable at Bob's laboratory?''
\end{quote}

\paragraph{The Fixed-Yield Transfer}
\begin{quote}
\itshape
\centering
``Given a fixed multi-resource requirement at Bob's laboratory, what is the minimum resource budget required from Alice?''
\end{quote}
\end{centering}

\subsection{Resource Sets and Conversion Interfaces}
\label{subsec:interfaces}

To formalize the two resource-transfer problems introduced above, we first characterize the sets of quantum states compatible with a prescribed resource allocation or yield requirement. The Fixed-Budget problem constrains the resources available at Alice's laboratory, whereas the Fixed-Yield problem imposes minimum resource requirements on the state delivered to Bob.

\begin{definition}[Resource Ceiling Set]
\label{def:ceiling-set}
For a fixed multi-resource budget $\vec{\mathcal B}\in\mathbb R_{\geq0}^{2}$, the \emph{Resource Ceiling Set} of agent $X$ is defined as
\begin{equation}
    \mathcal S_{\vec{\mathcal B}}^\downarrow
    :=
    \left\{
        \rho\in\mathcal S(\mathcal H_X)
        \;\middle|\;
        \vec M_X^\infty(\rho)
        \preceq\vec{\mathcal B}
    \right\}.
\end{equation}
\end{definition}

\begin{definition}[Resource Floor Set]
\label{def:floor-set}
For a fixed multi-resource target $\vec{\mathcal B}\in\mathbb R_{\geq0}^{2}$, the \emph{Resource Floor Set} of agent $X$ is defined as
\begin{equation}
    \mathcal S_{\vec{\mathcal B}}^\uparrow
    :=
    \left\{
        \rho\in\mathcal S(\mathcal H_X)
        \;\middle|\;
        \vec M_X^\infty(\rho)
        \succeq\vec{\mathcal B}
    \right\}.
\end{equation}
\end{definition}

The dependence of these sets on the agent $X$ is understood from context; when necessary, we explicitly write $\mathcal S_{X,\vec{\mathcal B}}^\downarrow$ and $\mathcal S_{X,\vec{\mathcal B}}^\uparrow$ to distinguish the corresponding local resource theories.

The operational significance of these sets follows from the assumed full asymptotic equivalence. Consider an agent whose active holdings contain an IID transfer asset $\gamma_X^{\otimes n}$ satisfying $\vec M_X^\infty(\gamma_X)\succeq\vec{\mathcal B}$. For any $\gamma'_X\in\mathcal S_{\vec{\mathcal B}}^\downarrow$, full asymptotic equivalence guarantees the asymptotic transformation $\gamma_X^{\otimes n}\xrightarrow{n\to\infty} (\gamma'_X)^{\otimes n}$. Conversely, resource monotonicity and the assumed regularity conditions preclude unit-rate preparation of IID assets whose resource vectors exceed that of the initial supply. The same construction applies to channel payment assets on $\mathcal H_G=\mathcal H_d^{\otimes k}$, with the infrastructure's
resource requirement specified through $\vec{M}_G^\infty$.

\smallskip

The two conversion problems involve competing optimization objectives arising from the partial ordering of resource vectors. We seek Pareto-optimal solutions~\cite{Miettinen1999nonlinear}, for which no feasible alternative improves one resource coordinate without worsening another. To select among such solutions, we introduce a preference parameter $p\in[0,1]$ specifying the relative priority assigned to the local and global resources, and define the weighted resource valuation
\begin{equation}
    M_{X|p}^\infty(\rho)
    :=
    pM_X^\infty(\rho)
    +(1-p)M_G^\infty(\rho).
\end{equation}
This valuation is itself a resource monotone under the induced multi-theory, and for $p\in(0,1)$ its optimizers are necessarily Pareto-optimal. To resolve degeneracies in the weighted optimization, we introduce the lexicographically ordered valuation
\begin{equation}
    \mathbf V_{X|p}(\rho)
    :=
    \begin{pmatrix}
        M_{X|p}^\infty(\rho)\\
        M_X^\infty(\rho)\\
        M_G^\infty(\rho)
    \end{pmatrix}.
\end{equation}
The lexicographic order compares vectors according to their first differing coordinate. The weighted valuation determines the primary optimization objective, while the local and global resource coordinates resolve successive degeneracies. The ordering of these secondary objectives is a matter of convention; reversing it may change the selected resource vectors but does not affect the validity of the results presented below.

\begin{definition}[Parametric Fixed-Budget Conversion Interface]
\label{def:fixed-budget-interface}
For a source allocation $\vec{\mathcal B}$ and preference parameter $p\in[0,1]$, the \emph{Fixed-Budget Conversion Interface} $\vec{\mathcal T}_{A\to B}^\Lambda (\vec{\mathcal B};p)$ returns the resource vector delivered to Bob under an optimal choice of the transmitted state,
\begin{equation}
    \vec{\mathcal T}_{A\to B}^\Lambda
    (\vec{\mathcal B};p)
    :=
    \vec M_B^\infty(\Lambda(\rho^*)),
    \label{eq:fixed-budget-interface}
\end{equation}
where
\begin{equation}
    \rho^*
    \in
    \underset{
        \rho\in\mathcal S_{A,\vec{\mathcal B}}^\downarrow
    }{\operatorname{arg\,lexmax}}
    \mathbf V_{B|p}(\Lambda(\rho)).
\end{equation}
\end{definition}

\begin{definition}[Parametric Fixed-Yield Conversion Interface]
\label{def:fixed-yield-interface}
For a destination target $\vec{\mathcal B}$ and preference parameter $p\in[0,1]$, the \emph{Fixed-Yield Conversion Interface} $\vec{\mathcal W}_{A\to B}^\Lambda (\vec{\mathcal B};p)$ returns the resource vector required from Alice under an optimal choice of the transmitted state,
\begin{equation}
    \vec{\mathcal W}_{A\to B}^\Lambda
    (\vec{\mathcal B};p)
    :=
    \vec M_A^\infty(\rho^*),
    \label{eq:fixed-yield-interface}
\end{equation}
where
\begin{equation}
    \rho^*
    \in
    \underset{
        \Lambda(\rho)\in
        \mathcal S_{B,\vec{\mathcal B}}^\uparrow
    }{\operatorname{arg\,lexmin}}
    \mathbf V_{A|p}(\rho).
\end{equation}
\end{definition}

The two interfaces characterize the optimal resource yield and allocation per transmitted system over the respective sets of
admissible IID transfer assets. Since the underlying state spaces are finite-dimensional and the regularized resource monotones are continuous, the feasible sets are compact. Lexicographic optimizers therefore exist whenever these sets are nonempty, and full asymptotic equivalence guarantees their asymptotic achievability from compatible IID resource supplies.

\smallskip

Although the optimizing quantum states need not be unique, the lexicographic ordering uniquely determines the optimized resource
vector while preserving the optimal weighted valuation and ensuring Pareto optimality for all $p\in[0,1]$. For $p<1$, the weighted
and local valuations already determine the global valuation; the third lexicographic criterion is retained to ensure uniqueness at $p=1$. Varying $p$ selects supported Pareto-optimal resource vectors, but need not span the entire Pareto frontier. Furthermore, increasing the source budget cannot decrease the optimal weighted yield, while increasing the destination requirement cannot decrease the minimum weighted expenditure, whenever the respective optimizations remain feasible. These properties of the conversion interfaces are established
in Appendix~\ref{app:moo}.
    
\section{Foreign and Local Asset Purchase}
\label{sec:asset_purchase}

\begin{figure}[htbp]
    \centering
    \begin{subfigure}[b]{0.48\textwidth}
        \centering
        \includegraphics[width=\linewidth]{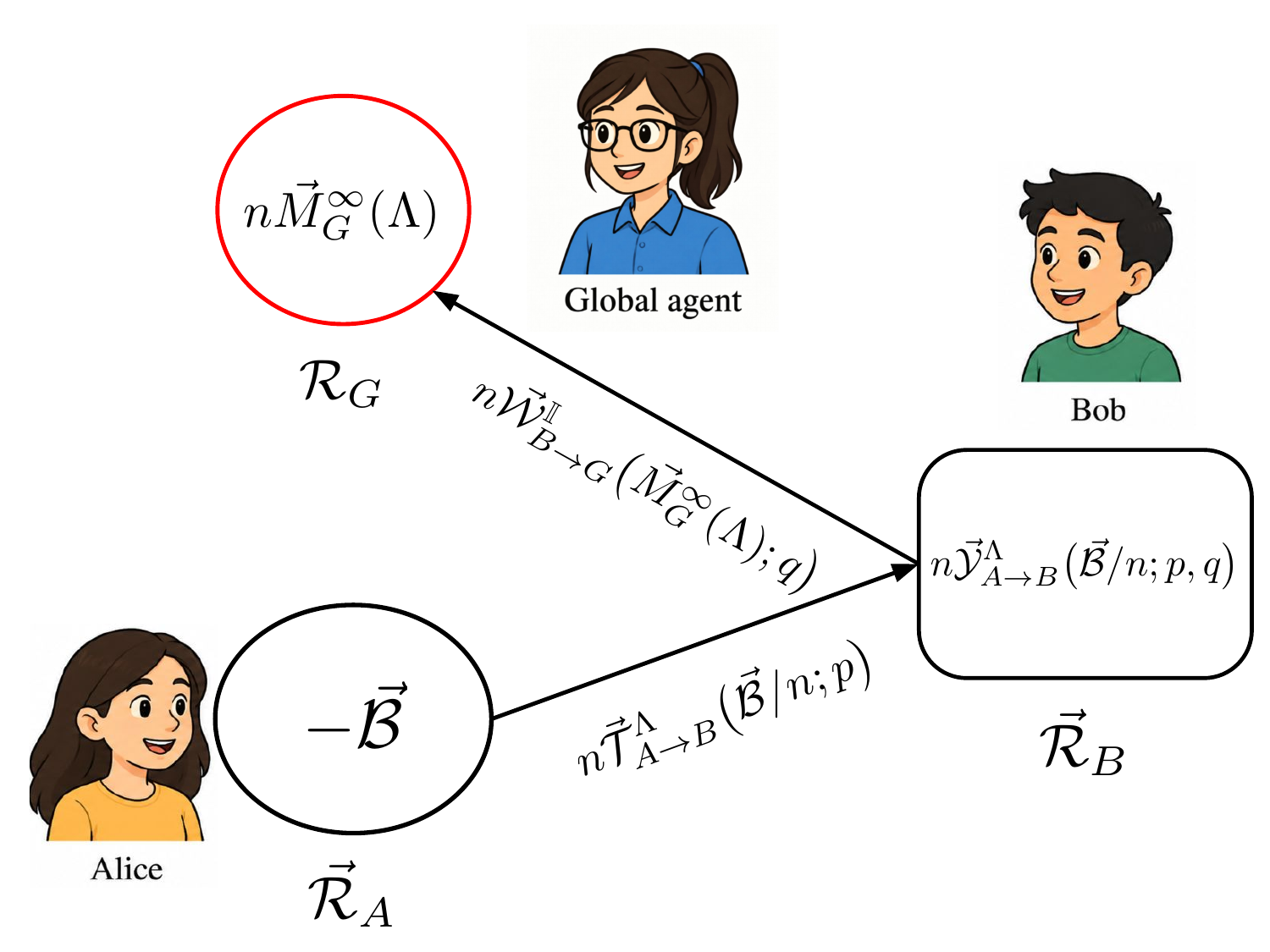}
        \caption{}
        \label{fig:foreign_asset_purchase}
    \end{subfigure}
    \hfill
    \begin{subfigure}[b]{0.48\textwidth}
        \centering
        \includegraphics[width=\linewidth]{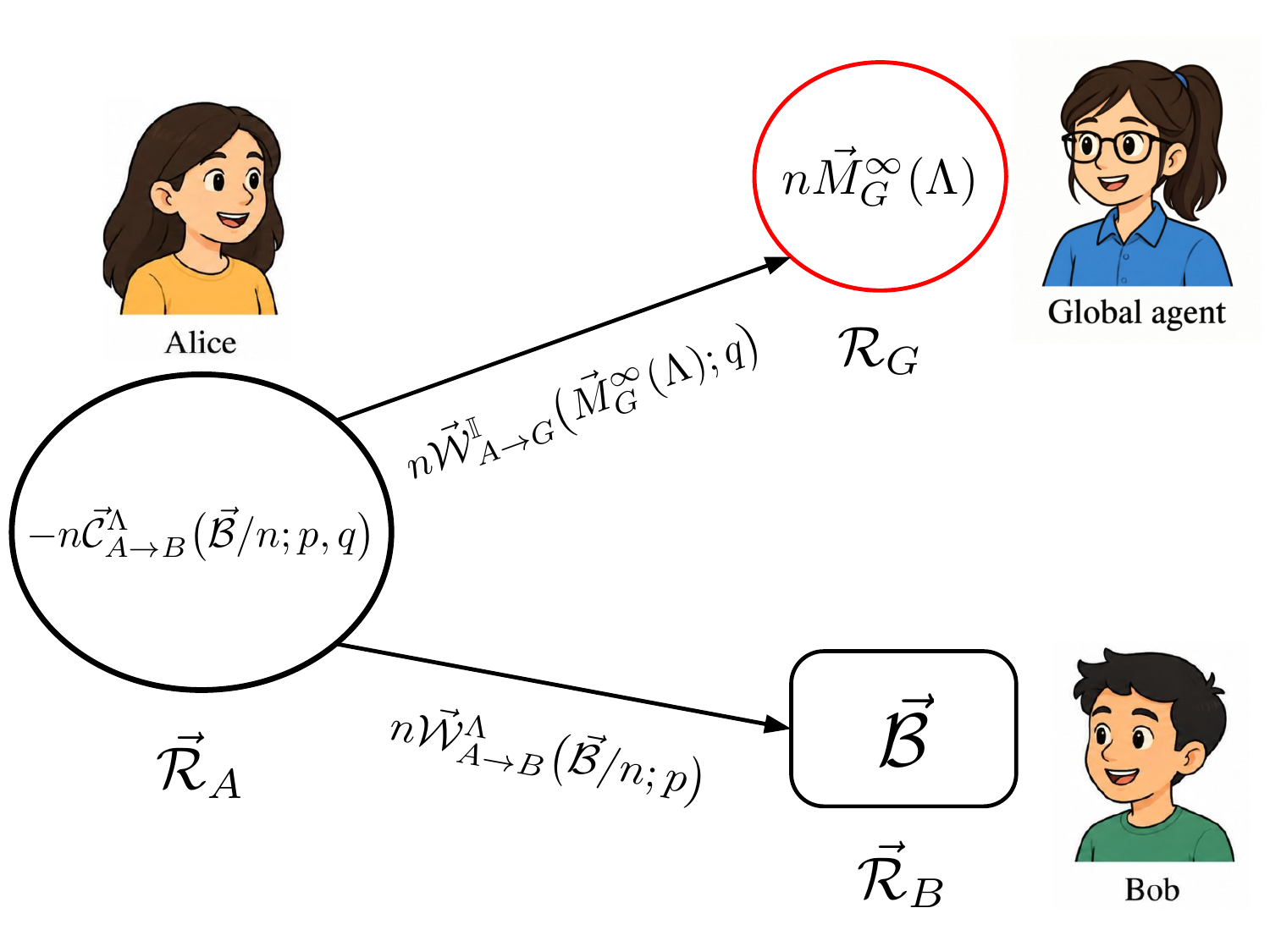}
        \caption{}
        \label{fig:local_asset_purchase}
    \end{subfigure}
    \caption{Schematics for (a) Foreign Asset Purchase and (b) Local Asset Purchase, with the channel payment borne by the buyer and seller, respectively.}
    \label{fig:asset_purchase}
\end{figure}

The conversion interfaces developed above characterize the optimal resource yield and expenditure associated with a prescribed transfer channel, without accounting for its implementation cost. We now incorporate this additional expenditure to describe complete resource transactions between Alice and Bob. Mirroring the structure of the conversion interfaces, we consider two complementary purchase scenarios, Foreign and Local Asset Purchase, illustrated in Fig.~\ref{fig:asset_purchase}. In the first, Bob purchases access to a resource-constrained quantum asset at Alice's laboratory and assumes responsibility for its subsequent transmission. In the second, Bob purchases a guaranteed resource yield at his own laboratory, with Alice assuming responsibility for both preparation and delivery. These two scenarios provide the operational setting for the asset yield and cost functions introduced below.

\begin{definition}[Foreign Asset Contract]
A \emph{Foreign Asset Contract} specifying a total resource allocation $\vec{\mathcal B}$ entitles the buyer to an IID quantum asset in the seller's laboratory, for an agreed block size $n$, where the buyer may select any asset from the Resource Ceiling Set $\mathcal S_{A,\vec{\mathcal B}/n}^\downarrow$.
\end{definition}

\begin{definition}[Local Asset Contract]
A \emph{Local Asset Contract} specifying a total destination yield $\vec{\mathcal B}$ guarantees the buyer an IID quantum asset in their own laboratory, for an agreed block size $n$, where the seller may select any asset whose delivered output belongs to the Resource Floor Set $\mathcal S_{B,\vec{\mathcal B}/n}^\uparrow$.
\end{definition}

The block size $n$ is fixed in advance by mutual agreement between the parties and is assumed to be large. Under a Foreign Asset Contract, Alice is responsible only for making the selected source asset available, without guaranteeing its resource value after transmission. Bob selects the asset and bears the channel implementation cost. Conversely, under a Local Asset Contract, Alice selects the transmitted asset and provisions the channel so that the delivered resource vector satisfies Bob's stipulated requirement. In both cases, the corresponding payment expenditure is determined through the Fixed-Yield Conversion Interface applied to the global infrastructure. 

\begin{proposition}[Foreign Asset Purchase Ledger Bounds]
\label{prop:foreign_asset_ledger}
Consider a Foreign Asset Contract specifying a total source resource allocation $\vec{\mathcal B}$, block length $n$, and preference parameters $p,q\in[0,1]$. For an optimally executed transaction, the portfolio ledger updates satisfy
\begin{equation}
\label{eq:foreign_asset_ledger_update}
    \vec L_A' \succeq \vec L_A-\vec{\mathcal B},
    \qquad
    \vec L_B' = \vec L_B
    +n\vec{\mathcal Y}_{A\to B}^{\Lambda}
    \left(\frac{\vec{\mathcal B}}{n};p,q \right),
\end{equation}
where the net resource yield per transmitted copy is
\begin{equation}
\label{eq:foreign_asset_yield}
\begin{aligned}
   \vec{\mathcal Y}_{A\to B}^{\Lambda}
    \left(\frac{\vec{\mathcal B}}{n};p,q \right)
    &:=
    \vec{\mathcal T}_{A\to B}^{\Lambda}
    \left(\frac{\vec{\mathcal B}}{n};p\right) -
    \vec{\mathcal W}_{B\to G}^{\mathbb I}
    \left(\vec M_G^\infty(\Lambda);q\right).
\end{aligned}
\end{equation}
When $p=q$, the net resource yield is lexicographically maximal under Bob's preference.
\end{proposition}

\begin{proof}
For a Foreign Asset Contract, the initial holdings of Alice take the form $\rho_A=\eta_A\otimes\gamma_A^{\otimes n}$, where $\gamma_A$ is the transmitted asset satisfying $\vec M_A^\infty(\gamma_A)\preceq\vec{\mathcal B}/n$. Bob selects this asset according to the lexicographic optimization defining the Fixed-Budget Conversion Interface, yielding the optimal delivered resource vector $\vec{\mathcal T}_{A\to B}^{\Lambda}(\vec{\mathcal B}/n;p)$. 

To provision the transfer channel, Bob supplies a payment asset from his initial holdings $\rho_B=\eta_B\otimes\omega_B^{\otimes n}$. As described in Appendix~\ref{app:network_operations}, Bob hands
the payment asset to the infrastructure provider through the ideal, costless identity channel $\mathbb I_{B\to G_B}$, denoted
here by $\mathbb I$. Accordingly, Bob selects $\omega_B$ such that
\begin{equation}
    \vec M_B^\infty(\omega_B)
    =
    \vec{\mathcal W}_{B\to G}^{\mathbb I}
    \left(\vec M_G^\infty(\Lambda);q\right).
\end{equation}
The stated ledger updates then follow from the assumed partition-specific additivity of resource valuations. When $p=q$,
both the delivered yield and the payment expenditure are evaluated under the same preference, so maximizing the former and minimizing the latter independently also maximizes their difference in lexicographic order.
\end{proof}

\begin{proposition}[Local Asset Purchase Ledger Bounds]
\label{prop:local_asset_ledger}
Consider a Local Asset Contract specifying a total destination resource requirement $\vec{\mathcal B}$, block length $n$, and preference parameters $p,q\in[0,1]$. For an optimally executed transaction, the portfolio ledger updates satisfy
\begin{equation}
\label{eq:local_asset_ledger_update}
    \vec L_A' =
    \vec L_A-n\vec{\mathcal C}_{A\to B}^{\Lambda}
    \left(\frac{\vec{\mathcal B}}{n};p,q \right),
    \qquad
    \vec L_B' \succeq \vec L_B+\vec{\mathcal B},
\end{equation}
where the total resource expenditure per transmitted copy is
\begin{equation}
\label{eq:local_asset_cost}
\begin{aligned}
   \vec{\mathcal C}_{A\to B}^{\Lambda}
    \left(\frac{\vec{\mathcal B}}{n};p,q \right)
    &:=
    \vec{\mathcal W}_{A\to B}^{\Lambda}
    \left(\frac{\vec{\mathcal B}}{n};p\right) +
    \vec{\mathcal W}_{A\to G}^{\mathbb I}
    \left(\vec M_G^\infty(\Lambda);q\right).
\end{aligned}
\end{equation}
When $p=q$, the total resource expenditure is lexicographically minimal under Alice's preference.
\end{proposition}

\begin{proof}
For a Local Asset Contract, Alice's initial holdings take the form $\rho_A=\eta_A\otimes\gamma_A^{\otimes n}\otimes\omega_A^{\otimes n}$, while Bob's initial holdings are given by $\rho_B=\eta_B$. The result then follows by the same argument as in the preceding proof.
\end{proof}

Although the conversion interfaces uniquely determine the optimized resource vector, the states attaining it may have
different resource valuations at the other end of the transfer. The agent selecting the transfer asset is free to choose among these states, and the complementary ledger update is therefore bounded rather than uniquely determined. Furthermore, the actual resource expenditure depends not only on the assets selected but also on their preparation. The preceding ledger updates assume that the transfer and channel payment assets have already been prepared. If an agent prepares an asset $\gamma_X^{\otimes n}$ from an IID supply $\kappa_X^{\otimes n}$ through admissible local operations, without retaining any surplus resources, the preparation incurs an additional expenditure of $n[\vec M_X^\infty(\kappa_X)-\vec M_X^\infty(\gamma_X)]$, bringing the total expenditure associated with the asset to $n\vec M_X^\infty(\kappa_X)$. The preparation expenditure vanishes
when the two states have identical resource valuations. For the coherence--purity multi-theory studied in Section~\ref{sec:coherence_loops}, the optimal retention of surplus resources and the resulting minimum preparation expenditure are established in Appendix~\ref{app:cp_fae}.

Both purchase scenarios are thus characterized through the same elementary conversion interfaces. Under a Foreign Asset Contract, the channel payment reduces the buyer's resource yield, while under a Local Asset Contract it contributes to the seller's total resource expenditure.

Finally, the prescribed resource allocations and expenditures must be supported by the participating agents' portfolios. For a Foreign Asset Contract, coverage of the source budget and the optimal channel payment requires
\begin{equation}
    \text{Alice:}\quad
    \vec L_A \succeq \vec{\mathcal B},
    \qquad
    \text{Bob:}\quad
    \vec L_B \succeq
    n\vec{\mathcal W}_{B\to G}^{\mathbb I}
    \left(\vec M_G^\infty(\Lambda);q\right).
\end{equation}
For a Local Asset Contract, both expenditures are borne by Alice, requiring
\begin{equation}
    \text{Alice:}\quad
    \vec L_A \succeq
    n\vec{\mathcal C}_{A\to B}^{\Lambda}
    \left(\frac{\vec{\mathcal B}}{n};p,q \right).
\end{equation}
The source-budget condition for the Foreign Asset Contract is conservative, since the selected transfer asset need not exhaust the prescribed allocation. These conditions establish solvency at the ledger level; physical implementability additionally requires that the corresponding allocations be supported by the agents' active holdings.

\section{An Application to Coherence Trade}
\label{sec:coherence_loops}

Agents with different reference bases can assign different coherence values to the same quantum state, allowing an asset that is incoherent for its sender to be resourceful for its receiver~\cite{baheti2026}. We establish the operational basis for analyzing these trades through coherence and purity budgets, and then consider a complete exchange comprising one purchase in each direction. The resulting ledger relations quantify both the resources received and the purity expended on communication. We first treat arbitrary reference bases in a fixed finite dimension and then specialize to mutually unbiased bases.

\subsection{Coherence--Purity Equivalence and the Transfer Infrastructure}
\label{subsec:coherence_infrastructure}

Fix a carrier dimension $d\geq2$, with $\mathcal H_A\simeq\mathcal H_B\simeq\mathcal H_d$. Let $r_A=\{|a_i\rangle\}_{i=0}^{d-1}$ and $r_B=\{|b_i\rangle\}_{i=0}^{d-1}$ be Alice's and Bob's orthonormal reference bases. We take $\mathcal O_X = \mathrm{MIO}_X$ to be the maximally incoherent operations in their respective bases $r_X$. As our local resource monotones, we use the relative entropy
of coherence~\cite{Plenio14}:
\begin{equation}
\begin{aligned}
    M_A^\infty(\rho)&=C_A(\rho)
    :=S(\Delta_{r_A}(\rho))-S(\rho),\\
    M_B^\infty(\rho)&=C_B(\rho)
    :=S(\Delta_{r_B}(\rho))-S(\rho),
\end{aligned}
\label{eq:loop_coherence_monotones}
\end{equation}
where $\Delta_r$ denotes dephasing in the basis $r$, with the product-basis extension understood for multiple carriers. The global theory is the resource theory of purity, with
\begin{equation}
    M_G^\infty(\rho)=P(\rho)
    :=\log\dim\mathcal H-S(\rho),
    \qquad \rho\in\mathcal S(\mathcal H).
    \label{eq:loop_purity_monotone}
\end{equation}
Thus a pure carrier has purity $\log d$. All entropies are measured in bits. Both monotones are additive on tensor products by additivity of the von Neumann entropy, so their regularizations coincide with the expressions above and satisfy the resource accounting assumptions of Section~\ref{sec:scenario_formalism}. Purity bounds coherence in every reference basis~\cite{Streltsov2018Purity}:
\begin{equation}
    C_r(\rho)\leq P(\rho).
    \label{eq:loop_coherence_purity_bound}
\end{equation}

The globally free operations preserve the normalized maximally mixed state, and $\mathcal O_G^{\mathrm{loc}}$ contains all such operations confined to an individual laboratory or service facility. The resource theory of purity is asymptotically reversible under these operations~\cite{Horodecki2003Information}. On a fixed Hilbert space, these operations coincide with the unital channels. The induced laboratory operations are therefore the unital maximally incoherent operations in the relevant reference basis.

\begin{proposition}[Full asymptotic equivalence of coherence and purity]
\label{prop:coherence_purity_fae}
For every fixed finite-dimensional Hilbert space and reference basis $r$, the induced coherence-purity theory under unital
maximally incoherent operations satisfies full asymptotic equivalence, in the sense of Definition~\ref{def:asym-rev}, with respect to the resource vector $(C_r,P)^T$.
\end{proposition}

The proof is given in Appendix~\ref{app:cp_fae}. Together with the reversibility of purity, this establishes the asymptotic accessibility assumptions required for our budget-level formulation.

\smallskip

For both contract structures, we consider the case in which the agents request identity transfer channels in both directions. The infrastructure implements these channels through $d$-dimensional teleportation~\cite{Ben93,Werner2001Teleportation}. The implementation resource consists of two $d$-dimensional systems, with $\mathcal H_G=\mathcal H_d\otimes\mathcal H_d$. To provide a communication service with no preferred coherence basis, the infrastructure employs standard teleportation preceded by an isotropic twirl of the implementation resource. The prescribed channel-implementation operation is therefore
\begin{equation}
    \mathcal O_G^{\mathrm{ch}}:=\{\mathcal E_{\mathrm{iso}}\},
    \qquad
    \mathcal E_{\mathrm{iso}}:
    \mathcal S(\mathcal H_d\otimes\mathcal H_G)
    \longrightarrow
    \mathcal S(\mathcal H_d),
    \label{eq:loop_teleportation_map}
\end{equation}
whose action on a transfer asset $\rho$ and implementation state $\omega$ induces the depolarizing channel~\cite{Horodecki1999Teleportation,BowenBose2001}
\begin{equation}
\begin{aligned}
    \mathcal E_{\mathrm{iso}}(\rho\otimes\omega)
    &=\lambda_\omega\rho
    +(1-\lambda_\omega)\frac{I_d}{d},\\
    \lambda_\omega
    &:=\frac{d^2\langle\Phi_d|\omega|\Phi_d\rangle-1}{d^2-1},
\end{aligned}
\label{eq:loop_teleportation_channel}
\end{equation}
where $|\Phi_d\rangle:=d^{-1/2}\sum_{j=0}^{d-1}|jj\rangle$ is a maximally entangled state in a fixed common basis.

\smallskip

Since depolarizing channels commute with dephasing in every reference basis, the resulting transfer channels are admissible
for arbitrary $r_A$ and $r_B$, giving $\mathfrak C_{G,A\to B} =\mathfrak C_{G,A\to B}^{\mathrm{adm}}$. Moreover, $\mathcal E_{\mathrm{iso}}(I_{d^3}/d^3)=I_d/d$, establishing that $\mathcal E_{\mathrm{iso}}\in\mathcal O_G$. By continuity of $\mathcal E_{\mathrm{iso}}$, the implementation set $\mathfrak I(\Lambda)$ is a closed subset of the compact state space $\mathcal S(\mathcal H_G)$ and is therefore compact.

\smallskip

The identity channel requires $\lambda_\omega=1$, which uniquely determines the implementation state $\Pi_0 := |\Phi_d\rangle\langle\Phi_d|$. Its simulation fee is thus
\begin{equation}
    M_G^\infty(\mathbb I)=P(\Pi_0)=2\log d,
    \qquad
    \vec M_G^\infty(\mathbb I)=(0,2\log d)^T.
    \label{eq:loop_simulation_fee}
\end{equation}
The paying agent can supply a pure, locally incoherent state $\omega_A=|a_0a_0\rangle\langle a_0a_0|$ or $\omega_B=|b_0b_0\rangle\langle b_0b_0|$, which the provider converts into $\Pi_0$ by a unitary operation within a service facility before distributing the implementation registers. These payment states simultaneously attain zero coherence and
the required purity, yielding
\begin{equation}
    \vec{\mathcal W}_{X\to G}^{\mathbb I}
    \bigl((0,2\log d)^T;q\bigr)
    =(0,2\log d)^T,
    \qquad X\in\{A,B\},
    \label{eq:loop_payment_interface}
\end{equation}
for every $q\in[0,1]$. More generally, the channel payment interface is independent of $q$ for every admissible purity requirement, as shown in Proposition~\ref{prop:cp_preferences}(i). The reverse transmission uses the same construction with the
endpoints exchanged.

\smallskip

Consider a complete exchange comprising one purchase in each direction, each involving $n$ uses of the identity channel. Each party commits an IID supply for preparing its outgoing transfer asset and pays for one transmission. Their initial holdings are
\begin{equation}
    \rho_X^{(0)}
    =\eta_X\otimes\gamma_X^{\otimes n}
    \otimes|0_X\rangle\langle0_X|^{\otimes2n},
    \qquad X\in\{A,B\},
    \label{eq:loop_initial_holdings}
\end{equation}
where $\gamma_X\in\mathcal S(\mathcal H_d)$, $|0_A\rangle:=|a_0\rangle$, $|0_B\rangle:=|b_0\rangle$, and $\eta_X$ denotes the passive holdings. We write
\begin{equation}
    \vec b_X
    :=\vec M_X^\infty(\gamma_X)
    =\bigl(b_X^{(l)},b_X^{(g)}\bigr)^T
    \label{eq:loop_committed_valuation}
\end{equation}
for the resource valuation per copy of the committed supply.

\smallskip

Irrespective of the contract style, identity transmission redistributes purity between the laboratories, while the two channel payments consume a total of $4n\log d$ purity units. Any purity lost during asset preparation increases this expenditure. For simplicity, here we consider preparations in which no surplus systems are retained, so that each agent's final holdings consist of its passive holdings and the received asset. The upper bound remains valid when surplus systems are retained, since their purity cannot exceed that of the committed supply. Writing $b_X'^{(g)}$ for the purity per carrier of the asset received by agent $X$, and $\Delta\vec L_X:=\vec L_X'-\vec L_X$, the individual changes satisfy
\begin{equation}
    \Delta L_X^{(g)}
    =nb_X'^{(g)}-nb_X^{(g)}-2n\log d
    \leq-n\log d,
    \qquad X\in\{A,B\},
    \label{eq:loop_individual_purity_debit}
\end{equation}
since $b_X'^{(g)}\leq\log d$ and $b_X^{(g)}\geq0$. Both parties therefore lose purity over the complete exchange, irrespective of the selected transfer assets.

\subsection{Exchange Between Mutually Unbiased Bases}
\label{subsec:coherence_circulation}

We now consider Alice's and Bob's reference bases to be mutually unbiased, such that $|\langle a_i|b_j\rangle|^2=1/d$ for all $i,j$. Their initial valuations satisfy
\begin{equation}
    g_X:=b_X^{(g)},\qquad 0\leq b_X^{(l)}\leq g_X\leq\log d,
    \qquad X\in\{A,B\}.
    \label{eq:loop_pure_input_valuations}
\end{equation}
For Local Asset Contracts, let both parties specify the destination requirements
\begin{equation}
    \vec{\mathcal B}_A
    =
    n(g_B,g_B)^T,
    \qquad
    \vec{\mathcal B}_B
    =
    n(g_A,g_A)^T.
    \label{eq:loop_local_targets}
\end{equation}
A locally incoherent state of purity $g$ has relative entropy of coherence $g$ in the complementary basis~\cite{Streltsov2018Purity}. Since identity transmission preserves purity and source coherence is non-negative, the Fixed-Yield Conversion Interfaces give
\begin{equation}
    \vec{\mathcal W}_{A\to B}^{\mathbb I}
    \bigl((g,g)^T;p\bigr)
    =
    \vec{\mathcal W}_{B\to A}^{\mathbb I}
    \bigl((g,g)^T;p\bigr)
    =
    (0,g)^T.
    \label{eq:loop_fixed_yield_values}
\end{equation}
Consider also Foreign Asset Contracts specifying the source allocations
\begin{equation}
    \vec{\mathcal B}_A=n(0,g_A)^T,
    \qquad
    \vec{\mathcal B}_B=n(0,g_B)^T.
    \label{eq:loop_foreign_allocations}
\end{equation}
Since coherence is bounded by purity, the same locally incoherent assets attain the maximal destination valuation permitted by these allocations, giving
\begin{equation}
    \vec{\mathcal T}_{A\to B}^{\mathbb I}
    \bigl((0,g)^T;p\bigr)
    =
    \vec{\mathcal T}_{B\to A}^{\mathbb I}
    \bigl((0,g)^T;p\bigr)
    =
    (g,g)^T.
    \label{eq:loop_fixed_budget_values}
\end{equation}
Both interface values hold for every $p\in[0,1]$. Proposition~\ref{prop:cp_preferences}(ii) establishes this preference independence more generally for arbitrary resource budgets $(c,g)^T$ satisfying $0\leq c\leq g\leq\log d$. Including the channel payment gives
\begin{equation}
    \vec{\mathcal C}_{A\to B}^{\mathbb I}
    \bigl((g,g)^T;p,q\bigr)
    =
    (0,g+2\log d)^T,
    \label{eq:loop_local_cost}
\end{equation}
and
\begin{equation}
    \vec{\mathcal Y}_{A\to B}^{\mathbb I}
    \bigl((0,g)^T;p,q\bigr)
    =
    (g,g-2\log d)^T,
    \label{eq:loop_foreign_yield}
\end{equation}
with identical values in the reverse direction, independently of both preference parameters.

\begin{proposition}[Resource exchange between mutually unbiased bases]
\label{prop:mub_exchange}
Consider a complete exchange between agents with mutually unbiased reference bases and initial holdings given by
Eq.~\eqref{eq:loop_initial_holdings}, with committed transfer supplies of resource valuations $\vec b_X=(b_X^{(l)},g_X)^T$. For Foreign Asset Contracts specifying the source allocations given by Eq.~\eqref{eq:loop_foreign_allocations} or Local Asset Contracts specifying the destination requirements given by Eq.~\eqref{eq:loop_local_targets}, the following ledger changes are asymptotically achievable:
\begin{equation}
    \Delta\vec L_X
    =
    n\begin{pmatrix}
        g_Y-b_X^{(l)}\\
        g_Y-g_X-2\log d
    \end{pmatrix},
    \qquad X,Y\in\{A,B\},\quad X\neq Y.
    \label{eq:loop_complementary_exchange}
\end{equation}
\end{proposition}

\begin{proof}
Since $\vec b_X\succeq(0,g_X)^T$, Proposition~\ref{prop:coherence_purity_fae} guarantees the asymptotic preparation of a locally incoherent IID transfer asset of purity $g_X$ per carrier from the committed supply. This preparation preserves purity and contributes $-n(b_X^{(l)},0)^T$ to agent $X$'s ledger change.

The prepared assets attain the optimal interface valuations in Eqs.~\eqref{eq:loop_fixed_yield_values} and~\eqref{eq:loop_fixed_budget_values}. Under either contract style, agent $X$ subsequently sends an asset with valuation $(0,g_X)^T$, receives an asset with valuation $(g_Y,g_Y)^T$, and expends $2n\log d$ purity units on communication. Including the preparation expenditure, the total ledger change is therefore
\begin{equation}
\begin{aligned}
    \Delta\vec L_X
    &=-n(b_X^{(l)},0)^T-n(0,g_X)^T\\
    &\quad+n(g_Y,g_Y)^T-n(0,2\log d)^T\\
    &=n(g_Y-b_X^{(l)},g_Y-g_X-2\log d)^T,
\end{aligned}
\end{equation}
under the leading-order accounting convention.
\end{proof}

\emph{Remark.}
The ledger changes of Proposition~\ref{prop:mub_exchange} also admit an exact single-shot realization. Let $U_X$ be a unitary diagonalizing $\gamma_X$ in the reference basis $r_X$. The channel
\begin{equation}
    \mathcal D_X(\rho)
    :=\Delta_{r_X}(U_X\rho U_X^\dagger)
\end{equation}
is unital and maximally incoherent, and maps $\gamma_X$ to an incoherent state of identical purity. This state attains the optimal interface valuations under either contract style. Similarly, since the channel payment asset and the required implementation resource $\Pi_0$ are both pure, the infrastructure can convert one into the other exactly through a single unitary operation. Together with the exact implementation of the identity channel, these transformations establish achievability for every positive integer $n$.

\medskip

\begin{figure}[htbp]
  \centering
  \includegraphics[width=0.85\linewidth]{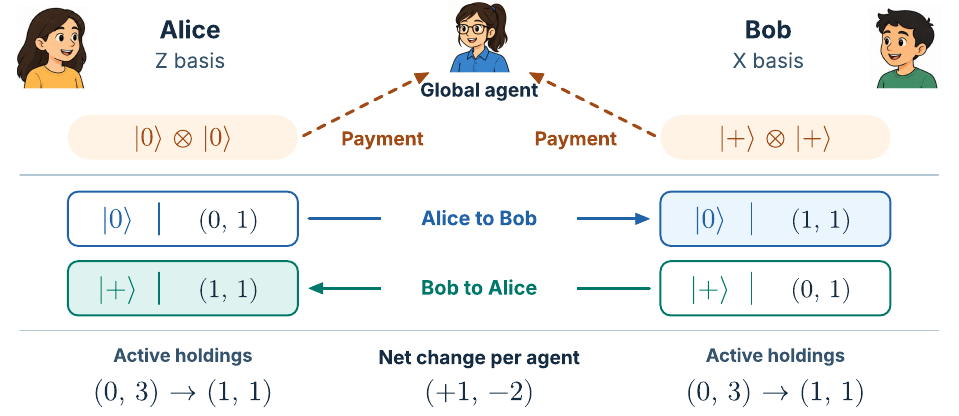}
  \caption{One complete exchange between Alice and Bob for $d=2$ and $n=1$. Each pair gives the local coherence and purity, in bits, evaluated in the indicated laboratory. The identity channel preserves each transmitted state, which is incoherent in the sender's basis and maximally coherent in the receiver's. Across the two transmissions, each agent supplies two pure qubits to the provider as payment for one channel use.}
  \label{fig:coherence_exchange}
\end{figure}

Both agents gain local coherence whenever $g_B>b_A^{(l)}$ and $g_A>b_B^{(l)}$. More generally, the combined change in their local coherence holdings is
\begin{equation}
    \Delta L_A^{(l)}+\Delta L_B^{(l)}
    =
    n\left[(g_A-b_A^{(l)})+(g_B-b_B^{(l)})\right]
    \geq 0.
\end{equation}
The combined coherence gain is thus determined by the difference between purity and local coherence in the committed transfer supplies. In particular, for initially incoherent supplies of equal purity $g$, the ledger changes reduce to
\begin{equation}
    \Delta\vec L_A
    =
    \Delta\vec L_B
    =
    n(g,-2\log d)^T.
    \label{eq:loop_incoherent_exchange}
\end{equation}
For example, consider qubit systems with Alice's and Bob's reference bases given by the $Z$ and $X$ bases, respectively. Taking $\gamma_A=|0\rangle\langle0|$ and $\gamma_B=|+\rangle\langle+|$, each agent gains one bit of local coherence and expends two bits of purity per exchanged qubit,  as illustrated in Fig.~\ref{fig:coherence_exchange}.

\smallskip

Consider a sequence of $K$ complete exchanges, each involving $n$ uses of the identity channel in each direction. Since each exchange incurs a total channel payment of $4n\log d$ purity units and admissible local processing cannot increase purity, the combined purity balance satisfies
\begin{equation}
    L_A^{(g)}(K)+L_B^{(g)}(K)
    \leq
    L_A^{(g)}(0)+L_B^{(g)}(0)-4nK\log d.
\end{equation}
Non-negativity of purity therefore gives
\begin{equation}
    K\leq
    \frac{L_A^{(g)}(0)+L_B^{(g)}(0)}
    {4n\log d}.
    \label{eq:loop_exchange_count}
\end{equation}
Since the ledger update Eq.~\eqref{eq:loop_complementary_exchange} admits a one-shot description, the bound holds for every positive integer $n$, including single-carrier transfers. Thus, although the incompatibility of the agents' reference bases permits both parties to gain local coherence through resource exchange, the purity expenditure associated with communication necessarily limits the number of exchanges sustainable from finite initial holdings.

\section{Conclusion}

We have developed a resource-theoretic framework for quantum resource trade between spatially separated agents subject to different local operational constraints. A central feature of our construction is the dual role of the global resource theory. It imposes a common operational constraint on the participating laboratories and quantifies the resource expenditure associated with communication between them. The resulting local multi-resource theories thus share a constituent resource theory, while the admissible transfer channels respect the operational restrictions of both laboratories.

Under full asymptotic equivalence, resource trade admits a budget-level description in terms of regularized resource monotones. For a prescribed transfer channel and fixed resource preferences, we have characterized the optimal IID resource yield attainable under a given source allocation and the minimum source expenditure required to satisfy a prescribed destination target. Incorporating the resource expenditure associated with channel implementation gives rise to two complementary purchase scenarios, distinguished by whether the buyer acquires a prescribed source allocation or a guaranteed destination yield. The associated communication costs enter the buyer's net resource yield and the seller's total resource expenditure, respectively.

As an application, we have investigated coherence trade between agents whose local resource theories of coherence are defined with respect to different bases, while the communication infrastructure is governed by the resource theory of purity. We have established that the multi-resource theory of coherence and purity admits full asymptotic equivalence, thereby enabling a budget-level analysis of coherence trade. The underlying distillation and formation protocols further characterize the extent to which surplus resources can be retained during state conversion. These results are of independent interest for the simultaneous manipulation of coherence and purity.

For mutually unbiased reference bases, we have shown that both agents can simultaneously increase their local coherence holdings through a complete exchange. The purity expenditure associated with communication nevertheless imposes a finite upper bound on the number of exchanges sustainable from finite initial holdings.

More broadly, our framework highlights the distinction between the amount of resource available to an agent locally and the amount that another agent can acquire through a constrained communication infrastructure. A natural extension is to consider networks of multiple agents trading different quantum resources under heterogeneous operational constraints. In such networks, the topology of the communication infrastructure, the direction and sequence of transactions, and the allocation of shared resources may play important roles in determining the efficiency of resource trade and the distribution and accumulation of quantum resources across the network.

\section*{Acknowledgements}
This work was supported by the National Science Centre, Poland, under OPUS 25 grant No.~UMO-2023/49/B/ST2/02468. The authors acknowledge the use of ChatGPT (OpenAI), powered by various versions of GPT-6, for assistance with derivations, literature review, and manuscript preparation. All AI-assisted material was reviewed and verified by the authors, who retain full responsibility for the scientific results and the content of this manuscript.

\bibliographystyle{unsrt}
\bibliography{sample}

\appendix

\section{Modelling Resource-Constrained Communication}
\label{app:network_structure}

The framework developed in Section~\ref{sec:scenario_formalism} considers resource exchange between agents whose operational capabilities are constrained both by their respective local resource theories and by the resources required to communicate. In this appendix, we elaborate on the operational structure of the communication network, discuss physical considerations motivating its construction, and relate our formulation to existing approaches to multi-resource manipulation.

\subsection{Operational Structure of the Network}
\label{app:network_operations}

We consider a distributed infrastructure provider offering \textit{high-volume, generic quantum communication services} to participating laboratories. Such a provider may possess considerable computational and resource-processing capabilities, while the communication services offered to its clients are implemented through a limited family of standardized operations.

An analogous distinction arises in classical communication networks. A telecommunications provider may operate facilities equipped with substantial general-purpose computational infrastructure, while relying on specialized hardware and standardized protocols for the efficient routing and forwarding of data at scale. Access to the communication network does not ordinarily grant clients access to the provider's general-purpose computational capabilities.

We adopt a similar operational separation in the quantum setting. The infrastructure provider operates local service facilities in the vicinity of the participating laboratories, connected to a network of resource-processing facilities. Within each facility, the provider may employ the full range of locally available operations $\mathcal O_G^{\mathrm{loc}}$ to process implementation resources. Communication between laboratories is mediated by a dedicated set of channel-implementation operations $\mathcal O_G^{\mathrm{ch}}$. Standardizing these operations allows the provider to offer the same communication primitives to agents operating under potentially different local resource theories.

This distinction is particularly relevant in a resource-theoretic setting. Suppose, for instance, that the global theory is purity and that a local agent is additionally constrained by coherence in the computational basis. The infrastructure provider can freely implement a Hadamard transformation under its own resource theory. If the agent could submit a pure incoherent qubit for arbitrary processing and subsequently retrieve it, the provider could supply the agent with a maximally coherent qubit at no global resource expenditure. Unrestricted access to the provider's internal processing capabilities would therefore enlarge the agent's effective set of local operations.

Accordingly, we restrict our attention to communication services compatible with the operational constraints of the participating laboratories, as formalized in Section~\ref{sec:scenario_formalism}. Symmetrically, the induced multi-resource theories governing the laboratories ensure that the agents themselves respect the resource constraints of the infrastructure.

Let $G_A$ and $G_B$ denote the local service facilities associated with Alice and Bob, respectively. Their proximity to the corresponding laboratories motivates modelling the collection of payment assets through the ideal, costless handover maps
\begin{equation}
    \mathbb I_{A\to G_A},
    \qquad
    \mathbb I_{B\to G_B}.
    \label{eq:local_collection_maps}
\end{equation}
Upon collection, the supplied systems come under the exclusive control of the infrastructure provider, which may subsequently transport them to its processing facilities and distribute the resulting implementation resources across the network. We assume that the internal transportation of payment assets to the processing facilities incurs no additional resource expenditure.

\subsection{Physical Motivation}
\label{app:network_motivation}

The operational structure described above raises a natural question. \emph{If the infrastructure provider already possesses the means to collect, transport and distribute quantum resources, why can the same communication links not be used to route the transfer assets themselves at no additional cost?}

While such routing may be physically possible in certain network architectures, the infrastructure required to transport and process standardized implementation resources need not offer a general-purpose quantum forwarding service. In particular, a provider handling a large volume of communication requests may favour dedicated procedures for resource collection, processing and distribution, reserving the transmission of arbitrary quantum states for a prescribed family of communication services.

A natural example arises in quantum networks organized around the distribution of entanglement as a standardized communication resource~\cite{Dahlberg2019LinkLayer}. Such networks may employ dedicated procedures for generating, processing, storing and distributing entanglement, with the resulting resources subsequently consumed to implement the requested transfer channels. Several practical and technological considerations motivate such an architecture.

\emph{Transmission losses and noise.}
The direct transmission of quantum states over long distances is susceptible to losses and accumulated noise. Quantum repeater architectures address these difficulties by establishing entanglement over shorter segments, employing entanglement purification and swapping to establish high-fidelity entanglement between distant endpoints~\cite{Briegel1998Repeaters,Dur1999Repeaters}. The establishment of the communication resource can therefore be undertaken independently of the state eventually transmitted.

\emph{Scalability.}
A network serving a large number of geographically distributed agents must accommodate communication requests between many different pairs of endpoints. Entanglement-based architectures allow such connections to be established dynamically through entanglement swapping across a fixed network of elementary links~\cite{Briegel1998Repeaters,Pant2019Routing}. The provider may therefore accommodate changing communication demands through different compositions of a common set of operations implemented by standardized hardware, facilitating the scaling of the network.

\emph{Collective resource processing.}
A provider serving a large number of communication requests may pool implementation resources and process them collectively. Entanglement distillation, for example, allows multiple imperfect entangled pairs to be converted into a smaller number of high-fidelity pairs~\cite{Bennett1996MixedState}. Operating on standardized resources facilitates such collective processing across communication requests involving otherwise unrelated transfer assets.

\emph{Communication latency.}
Implementation resources may be prepared and distributed in advance of individual communication requests. Subject to the availability and quality of quantum memories, maintaining a supply of previously established entanglement can reduce the time required to service subsequent requests~\cite{Ghaderibaneh2022}. The associated resources may then be replenished through the continued operation of the infrastructure. The payment supplied for a given transaction may therefore replenish a shared resource reserve, while the transfer itself
is serviced using previously prepared implementation resources.

\emph{Security considerations.}
The direct routing of quantum states through intermediate network nodes may expose the transmitted information to potentially untrusted components of the infrastructure. Entanglement-based communication allows the provider to establish connections between distant laboratories without requiring intermediate nodes to directly handle the transfer assets. In a teleportation-based architecture, for instance, intermediate nodes may participate exclusively in establishing the shared entanglement, while the operations involving the transfer asset are confined to the endpoints of the communication link~\cite{Ben93}. Such an operational separation may be particularly desirable in networks where the confidentiality of the transmitted quantum information is a concern.

These considerations motivate a network architecture in which the infrastructure provider possesses extensive capabilities for processing and distributing standardized implementation resources, while offering a restricted family of communication services to its clients. Consequently, even when the underlying physical links could support alternative modes of transmission, their availability for internal resource management does not imply their accessibility to the participating agents for arbitrary quantum communication. The teleportation-based infrastructure considered in Section~\ref{sec:coherence_loops} provides an idealized realization of this operational separation.

\subsection{Relation to Existing Frameworks}
\label{app:related_frameworks}

The resource-theoretic foundations of our framework draw extensively on the formulation of multi-resource theories developed by Sparaciari et al.~\cite{Sparaciari2020firstlawofgeneral}. Their construction considers quantum systems subject to multiple simultaneous operational constraints, each associated with a constituent single-resource theory. The allowed operations of the resulting multi-resource theory are obtained through the intersection of the free-operation sets of its constituent theories. We adopt this construction throughout
our work, together with their treatment of resource quantification and asymptotic equivalence, as discussed further in Appendix~\ref{app:resource_theories}.

In our setting, the simultaneous imposition of resource constraints arises naturally from the distributed nature of the resource-transfer problem. Each agent is governed by its own local resource theory, while the communication infrastructure introduces an additional resource constraint shared by the participating laboratories. Requiring both constraints to be respected within each laboratory yields the induced multi-resource theories with operational sets
\begin{equation}
    \vec{\mathcal O}_A
    =\mathcal O_A\cap\mathcal O_G^{\mathrm{loc}},
    \qquad
    \vec{\mathcal O}_B
    =\mathcal O_B\cap\mathcal O_G^{\mathrm{loc}}.
\end{equation}

The distributed nature of our setting also connects our work to the framework of Ganardi et al.~\cite{ganardi2026}, who consider composite quantum systems whose individual subsystems are governed by potentially different resource theories. They introduce consistency conditions relating the free states and operations of the composite theory to those of its constituent local theories. In particular, these conditions ensure that the local operational restrictions are respected when the composite theory is reduced to the corresponding individual subsystems under the prescribed free-state conditions.

Our construction shares the objective of preserving the operational constraints of the participating agents within a distributed setting. We implement this principle through an explicit specification of the communication infrastructure and the compatibility conditions imposed on its effective transfer channels. The local operational constraints themselves are multi-theoretic in the sense of Sparaciari et al.~\cite{Sparaciari2020firstlawofgeneral}, having been induced by the additional resource requirements of the communication network.

A distinguishing feature of this construction is that the local multi-resource theories share a constituent resource theory by construction. The same resource that constrains the local processing capabilities of both agents also determines the expenditure associated with communication between them. This provides a common resource valuation across laboratories governed by otherwise distinct operational constraints.

\section{Resource Theories and Asymptotic Equivalence}
\label{app:resource_theories}

\subsection{Single- and Multi-Resource Theories}
\label{app:single_and_multi_resource}

We briefly recall the elements of quantum resource theories relevant to our construction ~\cite{Chitambar19,Horodecki13}. Throughout, we consider finite dimensional quantum systems with Hilbert space $\mathcal H$ and state space $\mathcal S(\mathcal H)$. A quantum resource theory is specified by a set of free states $\mathcal F\subseteq\mathcal S(\mathcal H)$ and a set of allowed quantum operations $\mathcal O$. We denote such a theory by $\mathcal R := (\mathcal F,\mathcal O)$, with the underlying Hilbert space understood.

A distinction relevant to our work concerns the relationship between free states and free operations. Given a free-state set $\mathcal F$, one may construct the maximal set of resource-non-generating operations,
\begin{equation}
\mathcal O^{\mathrm{max}}(\mathcal F)
:=
\left\{
\Lambda\in\mathrm{CPTP}(\mathcal H)
\;\middle|\;
\Lambda(\mathcal F)\subseteq\mathcal F
\right\}.
\end{equation}
However, the free-state set does not uniquely determine the operational theory: any suitable restriction $\mathcal O\subseteq\mathcal O^{\mathrm{max}}(\mathcal F)$ also preserves the free states, while potentially admitting fewer state transformations. Conversely, one may begin by specifying the free operations and identify the states freely preparable under those operations. We adopt this operational perspective, which is particularly relevant when several resource theories constrain the same system simultaneously. The admissibility of operations between different Hilbert spaces, including the free introduction of ancillary systems, is determined by the operational restrictions of the theory under consideration.

For asymptotic transformations, a single-resource theory must be consistently extended to multiple copies of the underlying system. We denote the theory on $\mathcal H^{\otimes n}$ by $\mathcal R^{(n)}:=(\mathcal F^{(n)},\mathcal O^{(n)})$, with $\mathcal R^{(1)}=\mathcal R$. The extensions must respect the independent composition of quantum systems. In particular, for any positive integers $m,n$, we require
\begin{equation}
\mathcal F^{(m)}\otimes\mathcal F^{(n)}
\subseteq \mathcal F^{(m+n)},
\qquad
\mathcal O^{(m)}\otimes\mathcal O^{(n)}
\subseteq \mathcal O^{(m+n)}.
\end{equation}
The operations at each level must preserve the corresponding free-state set, $\Lambda(\mathcal F^{(n)})\subseteq\mathcal F^{(n)}$ for every $\Lambda\in\mathcal O^{(n)}$. These conditions ensure that independently prepared free states remain free when combined, and that independently admissible operations remain admissible on the composite system.

Importantly, the above inclusions need not be equalities. Multi-copy free states may possess correlations between subsystems, and the operational set $\mathcal O^{(n)}$ may contain collective transformations that cannot be decomposed into products of single-copy free operations. Thus, the multi-copy extension preserves the operational restrictions of the original theory while allowing genuinely collective processing. Resource monotones are correspondingly defined on each composite system, with the regularization introduced below quantifying their asymptotic behavior on IID input states.

The resource content of a state is quantified by a resource monotone $M$ satisfying
\begin{equation}
M(\Lambda(\rho)) \leq M(\rho), \qquad \forall\,\Lambda\in\mathcal O.
\end{equation}

For the asymptotic analysis considered in this work, we restrict attention to monotones admitting a well-defined regularization,
\begin{equation}
M^{\infty}(\rho) := \lim_{n\to\infty} \frac{1}{n} M(\rho^{\otimes n}).
\end{equation}
Regularized monotones are weakly additive, satisfying $M^{\infty}(\rho^{\otimes k}) =kM^{\infty}(\rho)$ for positive integers $k$. This property allows resource constraints on IID states to be expressed through their single-copy regularized valuations.

Finally, the free operations induce invariant subsets of the state space. A set $\mathcal S_I\subseteq\mathcal S(\mathcal H)$ is invariant if $\Lambda(\mathcal S_I)\subseteq\mathcal S_I$ for every $\Lambda\in\mathcal O$. In particular, the sublevel sets
\begin{equation}
    \mathcal S_{\leq m} := \left\{ \rho\in\mathcal S(\mathcal H) \;\middle|\; M^{\infty}(\rho)\leq m \right\}
\end{equation}
are invariant under free operations. This constitutes a generalization of the free state set which is itself an invariant set. Their multi-resource generalizations motivate the resource ceiling sets employed in the main text.

\medskip

It is often the case that an agent is simultaneously constrained by multiple single-resource theories. Naturally, multiple resource quantities are then required to meaningfully characterize the agent's operational capabilities. Consider $k>1$ resource theories $\mathcal R_i$, $i\in\{1,\ldots,k\}$, acting on the same state space $\mathcal S(\mathcal H)$, with respective sets of free operations $\mathcal O_i$. Following \cite{Sparaciari2020firstlawofgeneral}, we define the induced multi-theory by the intersection of the free operations of its constituent theories,
\begin{equation}
    \vec{\mathcal O} := \bigcap_{i=1}^{k}\mathcal O_i.
\end{equation}

Since the operations of the multi-theory belong to the free-operation sets of all constituent theories, they cannot create any of the corresponding resources. Consequently, the multi-theory inherits the resource monotones of each constituent theory, as well as their non-negative linear combinations. Let $M_i$ denote a resource monotone of the constituent theory $\mathcal R_i$. We define the resource vector associated with the induced multi-theory as
\begin{equation}
    \vec M(\rho):=
    \bigl(M_1(\rho),\ldots,M_k(\rho)\bigr)^T,
\end{equation}
and its regularized counterpart as
\begin{equation}
    \vec M^\infty(\rho):=
    \bigl(M_1^\infty(\rho),\ldots,M_k^\infty(\rho)\bigr)^T.
\end{equation}
Resource vectors are compared under the componentwise partial ordering, where $\vec x\preceq\vec y$ if and only if $x_i\leq y_i$ for every $i\in\{1,\ldots,k\}$.

For any $\Lambda \in\vec{\mathcal O}$, we have $\Lambda \in\mathcal O_i$ for every $i$. Monotonicity of each constituent resource monotone therefore implies
\begin{equation}
    \vec M^\infty(\Lambda(\rho))
    \preceq\vec M^\infty(\rho).
\end{equation}

For the remainder of this discussion, we restrict attention to two-resource theories for notational convenience, although the construction extends naturally to any finite number of resources.

Importantly, a state that is free under one constituent theory need not be free under the other. Furthermore, the induced multi-theory need not possess any jointly free states. The resulting theories can therefore be divided into two broad classes, distinguished by the intersection of their constituent free-state sets:

\begin{enumerate}
    \item[(i)] \textbf{Non-empty free-state intersection:}
    $\mathcal F_1\cap\mathcal F_2\neq\emptyset$.
    These theories possess a non-empty set of states that are simultaneously free with respect to both resources. This includes both nested free-state sets, such as $\mathcal F_1\subseteq\mathcal F_2$, and partially overlapping free-state sets with neither contained in the other. The induced operational set remains $\vec{\mathcal O}=\mathcal O_1\cap\mathcal O_2$, and may be strictly smaller than the maximal free-operation set associated with the common free states.

    \item[(ii)] \textbf{Empty free-state intersection:}
    $\mathcal F_1\cap\mathcal F_2=\emptyset$.
    These theories possess no state that is simultaneously free with respect to both resources. Every state is therefore resourceful in at least one constituent theory, and no state can be freely prepared from arbitrary inputs under the induced multi-theory.
\end{enumerate}

From the discussion above, it is clear that multi-theories cannot generally be characterized solely through their relation to a common free-state set, as is often done in single-resource theories. Instead, the relevant structures are invariant sets, defined analogously to those of single-resource theories. The free-state sets of the constituent theories are individually invariant under the operations of the induced multi-theory. Similarly, the resource ceiling sets introduced in the main text are invariant under these operations.

The authors of \cite{Sparaciari2020firstlawofgeneral} focus primarily on theories with an empty free-state intersection, deriving a generalized first law expressed through linear resource trade-off relations. While their results rely on additional technical assumptions, the empty-intersection condition captures the mutually exclusive nature of the underlying resource structures. However, this condition excludes combinations of many standard resource theories. For example, entanglement, magic, coherence, and purity share common free states, including the maximally mixed state, and therefore fall within the first class. Consequently, the first-law formulation addresses a particular class of multi-resource theories, motivating the development of frameworks that also accommodate overlapping free-state structures.

\subsection{Reversibility and Asymptotic Equivalence}
\label{app:reversibility}

In this appendix, we review the relationship between reversibility and asymptotic equivalence in single-resource theories and motivate the generalization of these concepts to multi-resource theories. In particular, we distinguish ordinary asymptotic equivalence from the stronger condition of full asymptotic equivalence employed in the main text.

\subsubsection{Single-Resource Theories}
Consider a single-resource theory with allowed operations $\mathcal{O}$ and free states $\mathcal{F}$ acting on a fixed Hilbert space $\mathcal{H}$. Following \cite{Sparaciari2020firstlawofgeneral}, we define allowed operational maps on $n$ copies using a sublinear workspace ancilla $\mathcal{H}_A$ as
\begin{equation}
    \tilde{\mathcal{E}}_n(\cdot) := \Tr_A \left[ \mathcal{E}_n \left( \cdot \otimes \eta_n^{(A)} \right) \right],
\end{equation}
where $\mathcal{E}_n \in \mathcal{O}^{(n + o(n))}$ is a free operation acting on the joint space $\mathcal{H}^{\otimes n} \otimes \mathcal{H}_A$, and the ancilla state $\eta_n^{(A)} \in \mathcal{S}(\mathcal{H}_A)$ satisfies $\log \dim \mathcal{H}_A = o(n)$. By sub-extensivity, its resource contribution is therefore $o(n)$.

The asymptotic conversion rate $R(\rho \to \sigma)$ between two states $\rho, \sigma \in \mathcal{S}(\mathcal{H})$ characterizes the maximum achievable yield of target states per copy of the initial state under free operations:
\begin{equation}
    R(\rho \to \sigma) := \sup \left\{ \lim_{n \to \infty} \frac{k_n}{n} \;\middle|\; 
    \begin{array}{l}
    \text{if } k_n \le n: \left\| \Tr_{n - k_n}[\tilde{\mathcal{E}}_n(\rho^{\otimes n})] - \sigma^{\otimes k_n} \right\|_1 \longrightarrow 0, \\
    \text{if } k_n > n: \left\| \tilde{\mathcal{E}}_{k_n}(\rho^{\otimes n} \otimes \gamma_{k_n - n}) - \sigma^{\otimes k_n} \right\|_1 \longrightarrow 0 \quad (\gamma_{k_n - n} \in \mathcal{F}^{(k_n - n)})
    \end{array}
    \right\}.
\end{equation}

\begin{definition}[Reversibility]
A single-resource theory is reversible if, for any pair of non-free states $\rho, \sigma \in \mathcal{S}(\mathcal{H}) \setminus \mathcal{F}$, the conversion rates satisfy $R(\rho \to \sigma) \in (0, \infty)$ and
\begin{equation}
    R(\rho \to \sigma) R(\sigma \to \rho) = 1.
\end{equation}
\end{definition}

Asymptotic reversibility depends on the class of admissible operations. While reversibility results have been established for general axiomatic constructions that satisfy reasonable conditions under asymptotically resource non-generating operations~\cite{rev_QRT}, reversibility may be lost under more restrictive operational classes \cite{Vidal01,VidCir01,Vollbrecht04,Yang05,Winter16}. For theories possessing a standard reference unit~\cite{Kuroiwa_2020} (a "golden state" $\sigma_{g}$ such as the maximally entangled state in entanglement theory), reversibility is often defined via the equality of distillation $E_D^\infty(\rho) := R(\rho \to \sigma_g)$ and formation $E_C^\infty(\rho) := 1/R(\sigma_g \to \rho)$ rates. More generally, reversibility can be formulated directly in terms of state interconversion rates, independently of the existence of a unique equivalence class of maximally resourceful states. Instead, state interconversion is governed by regularized resource monotones $M^\infty(\rho)$.

\begin{lemma}[Rate Ratio \cite{Horodecki2001EntanglementMeasures,Sparaciari2020firstlawofgeneral}]
In a reversible single-resource theory, the conversion rate between any two non-free states $\rho, \sigma \in \mathcal{S}(\mathcal{H}) \setminus \mathcal{F}$ is uniquely determined by the ratio of their regularized monotones:
\begin{equation}
    R(\rho \to \sigma) = \frac{M^\infty(\rho)}{M^\infty(\sigma)}.
\end{equation}
\end{lemma}

A crucial consequence of the above lemma is the uniqueness of the monotone: all valid regularized monotones $M^\infty$ in a reversible theory are strictly proportional to one another. For any fixed non-free reference state $\sigma_r$, any regularized monotone is uniquely fixed by $M^\infty(\rho) = R(\rho \to \sigma_r) M^\infty(\sigma_r)$. In particular, under the assumptions on the free-state sets of Ref.~\cite{Sparaciari2020firstlawofgeneral}, the regularized
relative entropy to the free set, $M^\infty(\rho) = \lim_{n\to\infty} \inf_{\gamma\in\mathcal F^{(n)}} \frac{1}{n}D(\rho^{\otimes n}\Vert\gamma)$ provides this unique resource quantifier whenever it is not identically zero.

\begin{definition}[Asymptotic Equivalence]
A resource theory satisfies asymptotic equivalence with respect to a regularized monotone $M^\infty$ if, for all states $\rho, \sigma \in \mathcal{S}(\mathcal{H})$ (including free states) satisfying $M^\infty(\rho) = M^\infty(\sigma)$, there exists a sequence of allowed operations $\{\tilde{\mathcal{E}}_n\}$ such that
\begin{equation}
    \lim_{n \to \infty} \left\| \tilde{\mathcal{E}}_n(\rho^{\otimes n}) - \sigma^{\otimes n} \right\|_1 = 0.
\end{equation}
\end{definition}

The distinction between reversibility and asymptotic equivalence lies primarily in their operational formulations. Reversibility characterizes the reciprocity of optimal asymptotic conversion rates between states, whereas asymptotic equivalence guarantees the existence of unit-rate transformations between states with equal resource values. Under the appropriate regularity assumptions, these two properties are equivalent for single-resource theories \cite{Sparaciari2020firstlawofgeneral}. Moreover, in the standard reversible setting, unit-rate transformations extend to states with smaller resource values: any target $\sigma$ satisfying $M^\infty(\rho)\geq M^\infty(\sigma)$ is asymptotically attainable from $\rho$. Thus, the regularized monotone characterizes the unit-rate asymptotically accessible resource sublevel set.

\subsubsection{Multi-Resource Theories}

The preceding relationship does not generalize directly to multi-resource theories. Multi-theories may lack jointly free states and consequently need not admit the free ancillary preparations ordinarily used to formulate dimension-changing state conversions. More generally, the presence of several independent resource constraints can prevent the reciprocity of scalar transformation rates.

To illustrate the latter point, consider two states with regularized resource vectors
\begin{equation}
    \vec M^\infty(\rho)=(a,b)^T,
    \qquad
    \vec M^\infty(\sigma)=(a,c)^T,
\end{equation}
where $0<a$ and $0<b<c$. Whenever the corresponding conversion rates are defined, monotonicity of the individual resources imposes
\begin{equation}
    R(\rho\to\sigma)\leq\frac{b}{c},
    \qquad
    R(\sigma\to\rho)\leq1.
\end{equation}
Consequently,
\begin{equation}
    R(\rho\to\sigma)R(\sigma\to\rho)
    \leq\frac{b}{c}<1.
\end{equation}
Thus, even when a multi-theory possesses jointly free states, its independent resource constraints may prevent reversibility in the conventional sense.

We therefore characterize multi-resource state interconversion through unit-rate transformations rather than reciprocal conversion rates. The natural generalization of asymptotic equivalence guarantees such transformations between states with identical resource vectors. For the resource-transfer framework considered in this work, however, we require the stronger property that a state can also be converted into any target whose resource vector is componentwise bounded by its own.

\begin{definition}[Full Asymptotic Equivalence]
\label{def:full_asymptotic_equivalence_app}
A multi-resource theory satisfies \emph{full asymptotic equivalence} with respect to a vector of regularized monotones $\vec M^\infty=(M_1^\infty,M_2^\infty)^T$ if, for any pair of states $\rho,\sigma\in\mathcal S(\mathcal H)$ satisfying
\begin{equation}
    \vec M^\infty(\rho)\succeq
    \vec M^\infty(\sigma),
\end{equation}
there exists a sequence of admissible multi-free operations
$\{\tilde{\mathcal E}_n\}$ such that
\begin{equation}
    \lim_{n\to\infty}
    \left\|
    \tilde{\mathcal E}_n(\rho^{\otimes n})
    -
    \sigma^{\otimes n}
    \right\|_1
    =0.
\end{equation}
\end{definition}

Full asymptotic equivalence therefore extends ordinary asymptotic equivalence from equal-resource states to the entire resource ceiling set. In particular, for any initial state $\rho$, every IID target state
\begin{equation}
    \sigma\in
    \mathcal S_{\vec M^\infty(\rho)}^{\downarrow}
    =
    \left\{
    \sigma\in\mathcal S(\mathcal H)
    \;\middle|\;
    \vec M^\infty(\sigma)
    \preceq\vec M^\infty(\rho)
    \right\}
\end{equation}
is asymptotically attainable at unit rate.

Importantly, full asymptotic equivalence does not generally follow from ordinary asymptotic equivalence. For multi-theories in which no two distinct resource vectors are comparable under the componentwise order, the two notions coincide, since there are no additional downward transformations to guarantee. In general, however, full asymptotic equivalence is a stronger operational property, providing the justification for the resource-ceiling characterization employed in our conversion interfaces.

\subsection{Relaxing Full Asymptotic Equivalence}
\label{app:relaxing_fae}

Full Asymptotic Equivalence (FAE) provides a sufficient operational foundation for the budget-level resource-transfer framework developed in the main text. However, requiring asymptotic accessibility between every pair of states with componentwise ordered resource vectors is a relatively strong condition that may not hold for general multi-resource theories. However, this may be established through weaker alternative assumptions on the available operations and auxiliary resource systems.

One possibility is \emph{catalytic full asymptotic equivalence}. Recall that the initial holdings of each agent admit the decomposition $\rho_X=\eta_X\otimes\sigma_X$. The passive holdings $\eta_X$ may participate in local processing provided that they are returned unchanged and uncorrelated with the remaining systems. These systems may therefore serve as catalysts for asymptotic transformations that are otherwise inaccessible \cite{LipkaBartosik2024Catalysis}. In particular, suppose that, for states $\rho$ and $\sigma$ satisfying $\vec M_X^\infty(\rho)\succeq\vec M_X^\infty(\sigma)$, suitable catalysts $\eta_{X,n}$ and admissible operations exist that asymptotically realize
\begin{equation}
    \rho^{\otimes n}\otimes\eta_{X,n}
    \longrightarrow
    \sigma^{\otimes n}\otimes\eta_{X,n}.
\end{equation}
When the requisite catalysts are available within the passive holdings, catalytic full asymptotic equivalence guarantees the same budget-level accessibility as FAE. Since the catalysts are returned unchanged and uncorrelated with the remaining systems, their contributions cancel in the portfolio accounting.

A distinct construction employs \emph{resource batteries}, as considered in Ref.~\cite{Sparaciari2020firstlawofgeneral}. In this setting, the multi-resource theory may satisfy ordinary asymptotic equivalence on an enlarged system incorporating batteries capable of storing the individual resources. For a transformation $\rho\to\sigma$, suitable initial and final battery states $\beta$ and $\beta'$ may compensate for the difference between the resource vectors, such that
\begin{equation}
    \vec M_X^\infty(\rho)
    +
    \vec M_X^\infty(\beta)
    =
    \vec M_X^\infty(\sigma)
    +
    \vec M_X^\infty(\beta').
\end{equation}
Under the corresponding battery-accessibility and additivity conditions, asymptotic equivalence can then establish the conversion of the combined states. Unlike catalysts, batteries generally undergo a net resource change, which must be included in the portfolio accounting. Such systems therefore belong to the active resource allocation whenever their resource content changes during a transaction.

These constructions illustrate that FAE is not necessary for the budget-level conversion framework. Catalytic full asymptotic equivalence provides an alternative sufficient condition under which the results of the main text remain directly applicable. Battery-mediated transformations can similarly establish the required accessibility, although their associated resource exchanges must be incorporated into the portfolio accounting.

\section{Multi-Objective Optimization and Pareto Frontiers}
\label{app:moo}

The conversion interfaces introduced in Section~\ref{subsec:interfaces} involve the simultaneous optimization of multiple resource quantities. In this appendix, we establish their relationship to Pareto optimality and derive their monotonicity and composition properties.

Let $\mathcal{H}$ be the Hilbert space of a single party, and suppose that party is subject to two regularized resource monotones $\vec{M}^{\infty}(\cdot) = (M_1^{\infty}(\cdot), M_2^{\infty}(\cdot))^T$, each arising from one of the single-resource theories intersected to form the party's induced multi-theory. Any such collection of monotones induces two natural spaces of interest. The first is the \emph{decision space} $S(\mathcal{H})$, the convex, compact set of physical density operators that the agent may actually choose to prepare or hold. The second is the \emph{objective space} $\mathbb{R}^2_{\geq 0}$, in which each state's performance is recorded as the vector of its resource values. The objective space carries the standard product partial order $\preceq$, where $\vec{x} \preceq \vec{y}$ if and only if $x_i \leq y_i$ for every coordinate $i$. To treat this problem using standard MOO techniques, it is this objective space, rather than the decision space itself, in which the notion of ``optimality'' that concerns us is phrased.

The resource ceiling and floor sets introduced in Section~\ref{subsec:budget_transfer} induce two corresponding
sets in objective space through the prescribed transfer channel $\Lambda:\mathcal S(\mathcal H_A)\to \mathcal S(\mathcal H_B)$. Given a source allocation $\vec{\mathcal{B}}_A$, we call the set of resource vectors achievable at the destination the \emph{deliverable set},
\begin{equation}
    S^{\downarrow}_{\vec{\mathcal{B}}_A, \Lambda} := \left\{ \vec{M}^{\infty}_B(\Lambda(\rho)) \;\middle|\; \rho \in S^{\downarrow}_{\vec{\mathcal{B}}_A} \right\} \subset \mathbb{R}^2_{\geq 0}.
    \label{eq:deliverable-app}
\end{equation}
Symmetrically, given a destination target $\vec{\mathcal{B}}_B$, the set of source-side resource vectors
capable of meeting that target after transmission through $\Lambda$ is the \emph{allocation set},
\begin{equation}
    S^{\uparrow}_{\vec{\mathcal{B}}_B, \Lambda} := \left\{ \vec{M}^{\infty}_A(\rho) \;\middle|\; \Lambda(\rho) \in S^{\uparrow}_{\vec{\mathcal{B}}_B} \right\} \subset \mathbb{R}^2_{\geq 0}.
    \label{eq:allocation-app}
\end{equation}
These two sets are precisely the domains over which Bob's yield-maximization and Alice's cost-minimization problems, respectively, are conducted.

Since the componentwise ordering of resource vectors is partial, a feasible set may contain several incomparable optimal vectors. We posit that any physically sensible solution to the conversion interfaces must be Pareto optimal. For a set $Y\subseteq\mathbb R_{\geq0}^2$, the maximizing Pareto frontier is defined as
\begin{equation}
\label{eq:max_pareto_frontier_def}
\mathcal{P}_{\max}(Y) := \left\{  \vec{\mathcal{B}}^* \in Y \;\middle|\; \nexists  \vec{\mathcal{B}} \in Y \text{ such that }  \vec{\mathcal{B}} \succ  \vec{\mathcal{B}}^* \right\},
\end{equation}
where $\vec x\prec\vec y$ denotes $\vec x\preceq\vec y$ with $\vec x\neq\vec y$. Correspondingly, the minimizing frontier is given as
\begin{equation}
\label{eq:min_pareto_frontier_def}
\mathcal{P}_{\min}(Y) := \left\{  \vec{\mathcal{B}}^* \in Y \;\middle|\; \nexists  \vec{\mathcal{B}} \in Y \text{ such that }  \vec{\mathcal{B}} \prec  \vec{\mathcal{B}}^* \right\}.
\end{equation}

We now turn to the task of identifying members of the Pareto frontier of a given set. For a preference parameter $p\in[0,1]$, define the
lexicographically ordered valuation of a resource vector as
\begin{equation}
    \mathbf V_p(\vec B)
    :=
    \bigl(
    pB^{(l)}+(1-p)B^{(g)},
    B^{(l)},B^{(g)}
    \bigr)^T.
\end{equation}
For any $p \in (0,1)$, the optimizer of the first vector entry over a compact feasible set is guaranteed to land on the Pareto frontier, since any vector improving on it in any coordinate without worsening the other would also score strictly better. At the boundary values $p\in\{0,1\}$, the weighted objective may also admit dominated optimizers. The secondary tie-breaking criterion ensures Pareto optimality in these cases. Since the deliverable and allocation sets are the resource-vector images of the feasible state sets, Definitions~\ref{def:fixed-budget-interface} and~\ref{def:fixed-yield-interface} admit the equivalent formulations
\begin{align}
    \vec{\mathcal T}^{\Lambda}_{A\to B}(\vec{\mathcal{B}}_A;p)
    &=
    \underset{\vec{\mathcal{B}}_B\in S^\downarrow_{\vec{\mathcal{B}}_A,\Lambda}}
    {\operatorname{arg\,lexmax}}\,
    \mathbf V_p(\vec{\mathcal{B}}_B),\\
    \vec{\mathcal W}^{\Lambda}_{A\to B}(\vec{\mathcal{B}}_B;p)
    &=
    \underset{\vec{\mathcal{B}}_A\in S^\uparrow_{\vec{\mathcal{B}}_B,\Lambda}}
    {\operatorname{arg\,lexmin}}\,
    \mathbf V_p(\vec{\mathcal{B}}_A),
    \label{eq:parametric-interfaces-app}
\end{align}
The following proposition establishes the monotonicity of the conversion interfaces and bounds their successive compositions.

\begin{proposition}[Monotonicity and Composition of Conversion Interfaces]
\label{prop:moo-monotone-app}
For any fixed preference parameter $p\in[0,1]$ and resource vectors $\vec{\mathcal{B}}_1 \succeq \vec{\mathcal{B}}_2$, the parametric conversion interfaces satisfy the following properties:

\begin{enumerate}
    \item[(i)] \textit{Lexicographic monotonicity:}
    \begin{align}
        \mathbf V_p\left(
            \vec{\mathcal T}_{A\to B}^{\Lambda}(\vec{\mathcal{B}}_1;p)
        \right)
        &\succeq_{\mathrm{lex}}
        \mathbf V_p\left(
            \vec{\mathcal T}_{A\to B}^{\Lambda}(\vec{\mathcal{B}}_2;p)
        \right),\\
        \mathbf V_p\left(
            \vec{\mathcal W}_{A\to B}^{\Lambda}(\vec{\mathcal{B}}_1;p)
        \right)
        &\succeq_{\mathrm{lex}}
        \mathbf V_p\left(
            \vec{\mathcal W}_{A\to B}^{\Lambda}(\vec{\mathcal{B}}_2;p)
        \right).
    \end{align}

    \item[(ii)] \textit{Guarantee of componentwise non-dominance:}
    \begin{align}
        \vec{\mathcal T}_{A\to B}^{\Lambda}(\vec{\mathcal{B}}_1;p)
        &\not\prec
        \vec{\mathcal T}_{A\to B}^{\Lambda}(\vec{\mathcal{B}}_2;p),\\
        \vec{\mathcal W}_{A\to B}^{\Lambda}(\vec{\mathcal{B}}_1;p)
        &\not\prec
        \vec{\mathcal W}_{A\to B}^{\Lambda}(\vec{\mathcal{B}}_2;p),
    \end{align}

    \item[(iii)] \textit{Composition inequalities.}
    For any $p'\in[0,1]$ and resource vector $\vec{\mathcal B}$,
    \begin{align}
        \mathbf V_{p'}\left(
            \vec{\mathcal W}_{A\to B}^{\Lambda}
            \left(
                \vec{\mathcal T}_{A\to B}^{\Lambda}
                (\vec{\mathcal B};p);p'
            \right)
        \right)
        &\preceq_{\mathrm{lex}}
        \mathbf V_{p'}(\vec{\mathcal B}),\\
        \mathbf V_{p'}\left(
            \vec{\mathcal T}_{A\to B}^{\Lambda}
            \left(
                \vec{\mathcal W}_{A\to B}^{\Lambda}
                (\vec{\mathcal B};p);p'
            \right)
        \right)
        &\succeq_{\mathrm{lex}}
        \mathbf V_{p'}(\vec{\mathcal B}).
    \end{align}
\end{enumerate}
All three statements hold whenever the corresponding optimization problems are feasible.
\end{proposition}

\begin{proof}
For $\vec{\mathcal{B}}_1 \succeq \vec{\mathcal{B}}_2$,
the feasible sets satisfy
\begin{equation}
    S^\downarrow_{\vec{\mathcal{B}}_2,\Lambda}
    \subseteq
    S^\downarrow_{\vec{\mathcal{B}}_1,\Lambda},
    \qquad
    S^\uparrow_{\vec{\mathcal{B}}_1,\Lambda}
    \subseteq
    S^\uparrow_{\vec{\mathcal{B}}_2,\Lambda}.
\end{equation}
The lexicographic maximum cannot decrease upon enlargement of its feasible set, while the lexicographic minimum cannot decrease upon restriction of its feasible set. This establishes (i). Statement (ii) follows immediately from (i), since $\vec x\prec\vec y$ implies $\mathbf V_p(\vec x)\prec_{\mathrm{lex}}\mathbf V_p(\vec y)$.

For (iii), any optimizer of the fixed-budget problem is feasible for the fixed-yield optimization at that yield, with resource expenditure bounded above by $\vec{\mathcal B}$. Conversely, any state attaining the optimal expenditure for a target $\vec{\mathcal B}$ is feasible for the fixed-budget optimization at that expenditure, delivering at least $\vec{\mathcal B}$ componentwise. The respective lexicographic optimizations establish both inequalities.
\end{proof}

While the monotonicity properties follow from the nesting of the feasible sets, the extent to which weighted optimization recovers the Pareto frontier depends on their geometry. In particular, convexity of the corresponding comprehensive hulls guarantees that every Pareto-optimal vector is attained by the weighted optimization for some $p\in[0,1]$~\cite{Zadeh1963cooperative, Boyd2004ConvexOptimization}. The following proposition gives sufficient curvature conditions on the resource monotones for this property to hold.

\begin{proposition}[Curvature conditions for exhaustive linear scalarization]
\label{prop:convex-concave-app} Fix a transfer channel $\Lambda : S(\mathcal H_A) \to S(\mathcal H_B)$.
\begin{enumerate}
\item[(i)] If $M_A^{(l)}$ and $M_A^{(g)}$ are convex, and $M_B^{(l)}$ and
$M_B^{(g)}$ are concave, then for every source allocation $\vec{\mathcal{B}}_A$ the comprehensive hull of the deliverable set $S^{\downarrow}_{\vec{\mathcal{B}}_A,\Lambda} - \mathbb{R}^2_{\geq 0}$ is convex, and the collection of weighted optimizers obtained by sweeping $p\in[0,1]$ contains the entire Pareto frontier $\mathcal{P}_{\max}(S^{\downarrow}_{\vec{\mathcal{B}}_A,\Lambda})$.
\item[(ii)] Under the same hypotheses, for every destination target $\vec{\mathcal{B}}_B$ the comprehensive hull of the allocation set $S^{\uparrow}_{\vec{\mathcal{B}}_B,\Lambda} + \mathbb{R}^2_{\geq 0}$ is convex, and the collection of weighted optimizers obtained by sweeping $p\in[0,1]$ contains the entire Pareto frontier $\mathcal{P}_{\min}(S^{\uparrow}_{\vec{\mathcal{B}}_B, \Lambda})$.
\end{enumerate}
\end{proposition}

\begin{proof}
We prove (i); the argument for (ii) follows analogously.

Convexity of $\vec{M}_A$ implies that its epigraph $\operatorname{epi}\vec M_A = \{(\rho, \vec{m}) \mid \vec{M}_A(\rho) \preceq \vec{m}\}$ is a convex set. Considering its intersection with the affine slice $\operatorname{epi}\vec M_A \cap \left( \mathcal S(\mathcal H_A)\times\{\vec{\mathcal{B}}_A \} \right)$ produces the convex ceiling set $\mathcal{S}_{\vec{\mathcal{B}}_A}^{\downarrow}$. Because quantum channels are linear maps, the mapped set $\Lambda(\mathcal{S}_{\vec{\mathcal{B}}_A}^{\downarrow})$ retains convexity in state space. Concavity of the monotones $\vec{M}_B$ guarantees the convexity of the hypograph $\operatorname{hypo}\vec{M}_B= \{(\sigma, \vec{m}) \mid \vec{m} \preceq \vec{M}_B(\sigma)\}$. Projection of its intersection with the convex set $\operatorname{hypo}\vec{M}_B \cap \left( \Lambda(\mathcal{S}_{\vec{\mathcal{B}}_A}^{\downarrow}) \times \mathbb{R}^2 \right)$ onto the resource vector coordinates produces the downward hull of the deliverable set $\mathcal{S}_{\vec{\mathcal{B}}_A, \Lambda}^{\downarrow} - \mathbb{R}^2_{\geq 0}$, which is convex. Invoking Zadeh's scalarization theorem~\cite{Zadeh1963cooperative,Boyd2004ConvexOptimization}, every Pareto-optimal vector on the frontier $\mathcal{P}_{\max}(\mathcal{S}^{\downarrow}_{\vec{\mathcal{B}}_A,\Lambda})$ is obtained as a solution to the linear optimization problem.
\end{proof}

\begin{figure}[htbp]
  \centering
  \includegraphics[width=0.85\linewidth]{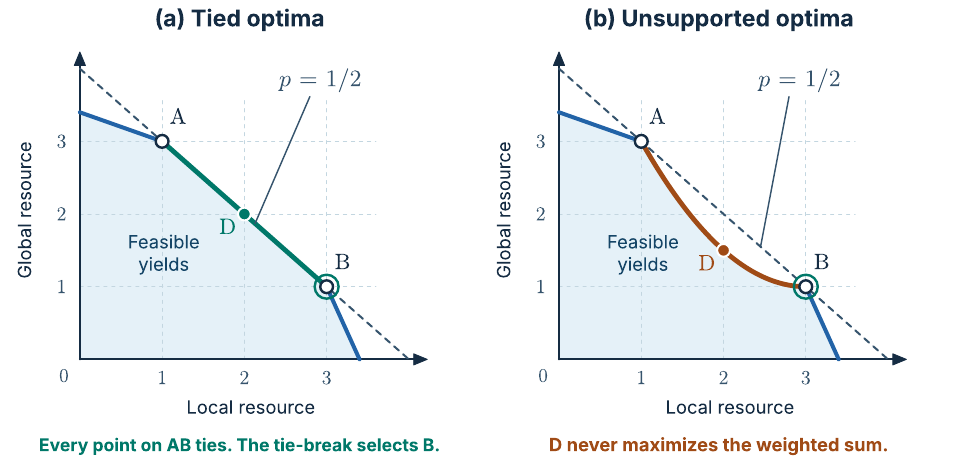}
  \caption{Two illustrative sets of feasible resource yields. The dashed line supports both sets at $p=1/2$, and the ring marks the lexicographic optimum at this weight. (a) Every point on the segment $AB$ maximizes the weighted sum, including $D=(2,2)$. Maximizing the local resource among these points selects $B$. (b) The Pareto-optimal point $D=(2,3/2)$ lies below the chord $AB$. For every weight, at least one endpoint gives a strictly larger weighted yield than $D$.}
  \label{fig:pareto_selection}
\end{figure}

The shared nature of the global monotone $M^{\infty}_G$ yields the following immediate corollary.

\begin{corollary}
\label{cor:affine-app}
If the global monotone $M^\infty_G$ is not affine, the curvature conditions of Proposition~\ref{prop:convex-concave-app} cannot be simultaneously satisfied for any transfer channel $\Lambda$.
\end{corollary}

This follows from the fact that $M^\infty_G$ appears in both parties' resource valuations and must therefore satisfy both convexity and concavity for the conditions of Proposition~\ref{prop:convex-concave-app} to hold. For example, the purity monotone \(P(\rho)\), which coincides with its regularization, is strictly convex and hence does not satisfy these conditions.

Importantly, the failure of these sufficient conditions does not establish that exhaustive recovery is impossible. Nevertheless, linear scalarization generally recovers only the supported Pareto-optimal points, while unsupported points on non-convex portions of the frontier may remain inaccessible [Fig.~\ref{fig:pareto_selection}(b)]. Even among supported optima, the lexicographic selection may exclude certain Pareto-optimal points [Fig.~\ref{fig:pareto_selection}(a)].

\section{Properties of the Coherence--Purity Multi-Theory}
\label{app:fae_coherence_purity}

We establish full asymptotic equivalence for the coherence--purity multi-theory of Section~\ref{sec:coherence_loops} and use the resulting construction to examine the cost of asset preparation. We then study the role of the preference parameters in channel payment and in transfers between mutually unbiased bases.

For a reference basis $r=\{|i\rangle\}_{i=1}^d$, the resource monotones are
\begin{equation}
    C_r(\rho)=S(\Delta_r(\rho))-S(\rho),
    \qquad
    P(\rho)=\log d-S(\rho),
\end{equation}
where $\Delta_r$ denotes complete dephasing in $r$. Both quantities are additive on tensor products, and $C_r(\rho)\leq P(\rho)$ follows from $S(\Delta_r(\rho))\leq\log d$. We use the product reference basis on composite systems.

The free operations of the induced multi-theory are the maximally incoherent operations (MIO) that preserve the normalized maximally mixed state. For a channel $\mathcal E$ between systems of dimensions $d_{\mathrm{in}}$ and $d_{\mathrm{out}}$, the latter condition reads
\begin{equation}
    \mathcal E\left(\frac{I_{\mathrm{in}}}{d_{\mathrm{in}}}\right)
    =\frac{I_{\mathrm{out}}}{d_{\mathrm{out}}}.
\end{equation}
For equal dimensions this reduces to unitality. Appending a maximally mixed system and discarding a subsystem are both admissible operations.

\subsection{Full Asymptotic Equivalence}
\label{app:cp_fae}

Our proof builds on the coherence distillation and formation protocols of Winter and Yang~\cite{Winter16} and Chitambar~\cite{Chitambar18}. By tracking the dimensions of the registers in these constructions, we identify the purity available in addition to the distilled coherence and show how to use both resources in formation.

\begin{proposition}[Full asymptotic equivalence of coherence and purity]
\label{prop:fae_cp_app}
Let $\rho,\sigma\in\mathcal S(\mathcal H_d)$. There exists a sequence of admissible operations $\{\widetilde{\mathcal E}_n\}$, assisted by the sublinear ancillary resources of Appendix~\ref{app:reversibility}, satisfying
\begin{equation}
    \lim_{n\to\infty}
    \left\|
        \widetilde{\mathcal E}_n(\rho^{\otimes n})
        -\sigma^{\otimes n}
    \right\|_1=0
\end{equation}
if and only if
\begin{equation}
    C_r(\rho)\geq C_r(\sigma),
    \qquad
    P(\rho)\geq P(\sigma).
\end{equation}
\end{proposition}

\begin{proof}
We first show that an arbitrary state $\omega$ admits a reversible asymptotic conversion into a maximally coherent register and a pure incoherent register. We then establish the required transformations between these canonical states. Throughout the proof, $\approx$ denotes vanishing trace-norm error, with pure states identified with their density operators.

\emph{Typical-subspace decomposition.}
Write $c:=C_r(\omega)$, $g:=P(\omega)$ and $h:=S(\Delta_r(\omega))$.
Then
\begin{equation}
    h=c+S(\omega),
    \qquad
    g-c=\log d-h.
    \label{eq:fae_resource_identity}
\end{equation}
The typical sequences of the diagonal of $\omega$ span an incoherent subspace of dimension $2^{nh+o(n)}$ whose projector $\Pi_n$ satisfies $\operatorname{Tr}(\Pi_n\omega^{\otimes n})\to1$. By the gentle measurement lemma~\cite{Winter99}, the normalized restriction to this subspace approaches $\omega^{\otimes n}$ in trace norm.

Choose the smallest integer $m$ for which $d^m$ accommodates the typical sequences. An incoherent permutation $U_n$ maps these sequences into the first $m$ carriers with the remaining carriers in a fixed basis state. Denoting the two registers by $A$ and $R$, respectively, we obtain
\begin{equation}
    U_n\omega^{\otimes n}U_n^\dagger
    \approx
    \widetilde\omega_n^A\otimes |0\rangle\langle0|_R,
    \label{eq:fae_typical_decomposition}
\end{equation}
where
\begin{equation}
    \log|A|=nh+o(n),
    \qquad
    \log|R|=n(g-c)+o(n).
    \label{eq:fae_register_dimensions}
\end{equation}
Thus the compression itself supplies the pure incoherent register $R$. Since $S(\widetilde\omega_n)=nS(\omega)+o(n)$, the remaining register has purity $P(\widetilde\omega_n)=nc+o(n)$. The permitted ancillary resources absorb sublinear discrepancies
in logarithmic register dimensions arising from coding and rounding.

\emph{Distillation.}
Consider a purification $|\psi\rangle_{SE}$ of $\omega$, with $S$ denoting the system and $E$ the purifying register. Following Chitambar~\cite{Chitambar18}, we analyse distillation on $|\psi\rangle_{SE}^{\otimes n}$ using the covering construction of
Winter and Yang~\cite{Winter16}. Only the system registers are processed, with the identity action on $E^{\otimes n}$ understood. After the compression in Eq.~\eqref{eq:fae_typical_decomposition}, the construction relabels a set of typical sequences of probability approaching one in $A$ by registers $Q,M,B$, with
\begin{equation}
    \log|Q|=o(n),\qquad
    \log|M|=nc+o(n),\qquad
    \log|B|=nS(\omega)+o(n).
\end{equation}
The protocol dephases $Q$, applies a controlled unitary
\begin{equation}
    W_n := \sum_{q,m}|qm\rangle\langle qm|_{QM}\otimes U_{qm}^{B},
    \label{eq:fae_controlled_distillation}
\end{equation}
and discards $Q$ and $B$. The resulting channel is dephasing-covariant (DIO)~\cite{Chitambar18}, hence MIO. It also preserves the normalized maximally mixed state, as each of the three operations has this property.

For a register of dimension $D$, denote the maximally coherent state by
\begin{equation}
    \varphi_D := |\varphi_D\rangle\langle\varphi_D|,
    \qquad
    |\varphi_D\rangle := \frac{1}{\sqrt D}\sum_{j=1}^D|j\rangle .
\end{equation}
The output on $M$ approaches $\varphi_{|M|}$. Retaining $R$ therefore gives the asymptotic transformation
\begin{equation}
    \omega^{\otimes n}
    \longrightarrow
    \varphi_{|M|}\otimes|0\rangle\langle0|_R .
    \label{eq:fae_canonical_distillation}
\end{equation}
The canonical state has coherence $\log|M|=nc+o(n)$ and purity $\log|M|+\log|R|=ng+o(n)$.

\emph{Formation.}
For the reverse transformation, the packing construction of Chitambar~\cite{Chitambar18} gives a purification of the effective
typical state that is approximated, after incoherent relabelling of the system, by
\begin{equation}
    |\Psi_n\rangle
    :=\sum_{l=1}^{L}\alpha_l |l\rangle_{A_1}
    \frac{1}{\sqrt K}\sum_{k=1}^{K}
    |k\rangle_{A_2}|\chi_{lk}\rangle_E,
    \label{eq:fae_formation_decomposition}
\end{equation}
where $L:=|A_1|$, $K:=|A_2|$, $\sum_l|\alpha_l|^2=1$ and $\langle\chi_{lk'}|\chi_{lk}\rangle=\delta_{kk'}$ for each $l$.
Here $\log L=nc+o(n)$ and $\log(LK)=nh+o(n)$.

The first step of Chitambar's formation protocol~\cite[Eq.~(5)]{Chitambar18} uses a DIO channel to convert $\varphi_L$ into
$\theta:=|v\rangle\langle v|$, where $|v\rangle:=\sum_l\alpha_l|l\rangle$. When the probabilities $|\alpha_l|^2$ are nonuniform, no unital DIO channel can implement this conversion. Indeed, any such channel $\mathcal N$ satisfies
\[
    \Delta_r(\mathcal N(\varphi_L))
    =\mathcal N(\Delta_r(\varphi_L))
    =\mathcal N(I/L)=I/L.
\]
For $L>1$, we implement this step using the measure-and-prepare channel
\begin{equation}
    \mathcal E_\theta(X)
    :=\operatorname{Tr}(X\varphi_L)\theta
    +\frac{\operatorname{Tr}[X(I-\varphi_L)]}{L-1}(I-\theta).
    \label{eq:fae_E1}
\end{equation}
It maps $\varphi_L$ to $\theta$ and $I$ to $I$. For every incoherent state $\delta$, we have $\operatorname{Tr}(\delta\varphi_L)=1/L$, so $\mathcal E_\theta(\delta)=I/L$. Thus $\mathcal E_\theta$ is unital and MIO. For $L=1$ the identity suffices.

We then use the formation isometry of Chitambar~\cite[Eq.~(6)]{Chitambar18}
\begin{equation}
    V:=\sum_{l=1}^{L}|l\rangle\langle l|_{A_1}
    \otimes\frac{1}{\sqrt K}\sum_{k=1}^{K}
    |k\rangle_{A_2}|\chi_{lk}\rangle_E
    \label{eq:fae_formation_isometry}
\end{equation}
and the channel $\mathcal V(X):=\operatorname{Tr}_E(VXV^\dagger)$. Orthogonality of the environmental states for each $l$ gives $\mathcal V(|l\rangle\langle l|)=|l\rangle\langle l|\otimes I_{A_2}/K$. Thus $\mathcal V$ is MIO and satisfies
\begin{equation}
    \mathcal V\left(\frac{I_{A_1}}{L}\right)
    =\frac{I_{A_1A_2}}{LK}.
    \label{eq:fae_formation_identity}
\end{equation}
Since $V|v\rangle=|\Psi_n\rangle$, the state $\mathcal V(\theta)$ approaches the effective typical state. Combining it with the pure incoherent register $R$ and undoing the basis relabelling yields
\begin{equation}
    \varphi_L\otimes|0\rangle\langle0|_R
    \longrightarrow\omega^{\otimes n}
    \label{eq:fae_canonical_formation}
\end{equation}
with vanishing trace-norm error. The required registers have $\log L=nc+o(n)$ and $\log|R|=n(g-c)+o(n)$.

\emph{Conversion between canonical states.}
We count resources in maximally coherent qubits and pure incoherent qubits. By Eq.~\eqref{eq:fae_E1}, a maximally coherent state can be converted into a uniform superposition over any subset of its basis vectors.

Let $(c,g)^T$ and $(c',g')^T$ be the resource vectors of $\rho$ and $\sigma$, respectively. To leading order, distillation supplies $nc$ coherent bits and $n(g-c)$ pure incoherent bits. Reserve $nc'$ coherent bits for formation. Formation also requires $n(g'-c')$ pure incoherent bits, leaving a shortfall per input copy of
\begin{equation}
    \delta:=\max\{0,(g'-c')-(g-c)\}\leq c-c',
    \label{eq:cp_preparation_cost}
\end{equation}
where the inequality follows from $g\geq g'$. Applying Eq.~\eqref{eq:fae_E1} with a pure incoherent target to $n\delta$ of the remaining coherent bits supplies exactly this shortfall.

Any shortfalls due to rounding and the coding overheads amount to $o(n)$ bits and can be covered by the permitted sublinear ancillary resources. Contractivity of the trace norm and the triangle inequality give
\begin{equation}
    \left\|\widetilde{\mathcal E}_n(\rho^{\otimes n})
    -\sigma^{\otimes n}\right\|_1\longrightarrow0.
    \label{eq:fae_unit_rate_conversion}
\end{equation}
Conversely, monotonicity and asymptotic continuity of both resource measures imply the componentwise inequalities, since the ancillary contribution is sublinear.
\end{proof}

\emph{Remark on preparation expenditure.}
The unused registers can be retained independently of the target. They carry $g-g'$ bits of purity and $c-c'-\delta=\min\{c-c',g-g'\}$ bits of coherence per input copy to leading order. For an uncorrelated remainder, monotonicity and additivity bound these quantities by $g-g'$ and $c-c'$, respectively, while coherence is further bounded by the remaining purity. Retaining these registers therefore minimizes the additional preparation expenditure of Section~3, reducing it from $n(c-c',g-g')^T$ to $n(\delta,0)^T$. The optimal retention of surplus resources therefore constitutes an additional operational freedom of the
coherence--purity multi-theory beyond the accessibility guaranteed by full asymptotic equivalence. In Section~\ref{subsec:coherence_circulation}, the outgoing asset is locally incoherent and retains all the purity of the committed supply. Hence $g'=g$ and $c'=0$, so the loss of $nc$ bits of coherence during preparation is unavoidable.

\subsection{Independence of Preference Parameters}
\label{app:cp_preferences}

For mutually unbiased bases, every pure basis state of the sender is maximally coherent in the receiver's basis. Thus the free set of the sender's coherence theory contains states that simultaneously maximize both resource coordinates at the destination. At any fixed purity, every state diagonal in the sender's basis attains the largest coherence compatible with that purity at the destination.

Whenever the feasible destination vectors have a componentwise greatest element, the Fixed-Budget Conversion Interface selects it for every preference parameter. The analogous statement holds for a componentwise least element in the Fixed-Yield Conversion Interface. Indeed, a strict improvement in at least one coordinate with no loss in the other either improves the weighted objective or resolves a tie in the same direction under the lexicographic order. This also covers the endpoint weights.

\begin{proposition}[Preference-independent conversion interfaces]
\label{prop:cp_preferences}
Let $p,q\in[0,1]$ denote the transfer and payment preference parameters, respectively. The following interface valuations hold for every choice of $p$ and $q$.
\begin{enumerate}
    \item[(i)] \emph{Channel payment.}
    For a payment register of dimension $D$ and a global purity requirement $0\leq g\leq\log D$, either paying agent $X\in\{A,B\}$ satisfies
    \begin{equation}
        \vec{\mathcal W}_{X\to G}^{\mathbb I}
        \bigl((0,g)^T;q\bigr)=(0,g)^T.
        \label{eq:cp_payment_independence}
    \end{equation}
    \item[(ii)] \emph{Transfer between mutually unbiased bases.}
    Suppose that $r_A$ and $r_B$ are mutually unbiased and the prescribed transfer channel is the identity. For $X,Y\in\{A,B\}$ with $X\neq Y$ and $0\leq c\leq g\leq\log d$,
    \begin{align}
        \vec{\mathcal T}_{X\to Y}^{\mathbb I}
        \bigl((c,g)^T;p\bigr)&=(g,g)^T,
        \label{eq:cp_budget_independence}\\
        \vec{\mathcal W}_{X\to Y}^{\mathbb I}
        \bigl((c,g)^T;p\bigr)&=(0,g)^T.
        \label{eq:cp_yield_independence}
    \end{align}
\end{enumerate}
\end{proposition}

\begin{proof}
In any reference basis, incoherent states attain every purity between zero and the maximum. For (i), every feasible payment has purity at least $g$ and non-negative local coherence. An incoherent state of purity $g$ attains both lower bounds simultaneously.

For (ii), let $\delta$ be diagonal in $r_X$ with $P(\delta)=g$. Mutual unbiasedness gives $\Delta_{r_Y}(\delta)=I_d/d$, so that
\begin{equation}
    C_X(\delta)=0,\qquad C_Y(\delta)=\log d-S(\delta)=g.
\end{equation}
Under a source allocation $(c,g)^T$, identity transmission preserves the purity bound $g$, which also bounds the delivered coherence. The state $\delta$ attains the resulting componentwise maximum $(g,g)^T$.

Conversely, meeting a destination requirement $(c,g)^T$ requires at least $g$ units of source purity. The same state $\delta$
delivers $(g,g)^T\succeq(c,g)^T$ at zero source coherence, attaining the componentwise minimum $(0,g)^T$.
\end{proof}

For the exchanges in Section~\ref{subsec:coherence_circulation}, both the net yield and the total expenditure are therefore independent of the preference parameters $(p,q)$.

\end{document}